\documentclass[11pt,a4paper]{article}
\usepackage{amsmath, bbm, longtable, paralist, setspace}
\usepackage[top=1.56in, bottom=1.56in, left=1.2in, right=1.2in]{geometry}
\usepackage[font=small]{caption}
\DeclareCaptionStyle{italic}[justification=centering]{labelfont={bf},textfont={it},labelsep=colon}
\usepackage{graphicx,psfrag,epsf}
\usepackage{enumerate}
\usepackage[round]{natbib}
\usepackage{url} 
\usepackage{booktabs, subfig, bm, paralist, mathpazo, tikz, microtype, dsfont, rotating} 
\usepackage[pdftex,colorlinks=true]{hyperref}
\definecolor{darkblue}{rgb}{0,0,.6}
\hypersetup{citecolor=darkblue,linkcolor=darkblue,urlcolor=darkblue}

\newcommand{\blind}{0}
\newcommand{\Rlogo}{\protect\includegraphics[height=1.8ex,keepaspectratio]{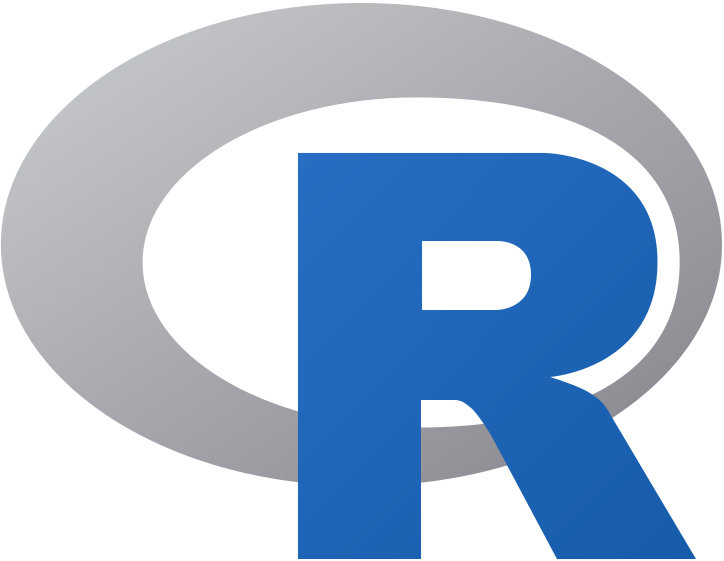}}

\graphicspath{{plots/}}

\newsavebox\CBox

\definecolor{a0}{rgb}{0.0, 0.5, 0.0}
\definecolor{bistre}{rgb}{0.24, 0.17, 0.12}
\definecolor{amethyst}{rgb}{0.6, 0.4, 0.8}
\definecolor{blue-violet}{rgb}{0.54, 0.17, 0.89}
\definecolor{Rcolor}{RGB}{150,160,190}
\definecolor{blush}{rgb}{0.87, 0.36, 0.51}
\definecolor{brightturquoise}{rgb}{0.03, 0.91, 0.87}
\definecolor{burntorange}{rgb}{0.8, 0.33, 0.0}

\usepackage{orcidlink}
\usepackage{amssymb,amsthm,mathtools}
\usepackage{algorithm,algpseudocode,placeins,appendix}
\usepackage{array,tabularx,multirow}

\newtheorem{proposition}{Proposition}[section]

\newcommand{\dd}{\,\mathrm{d}}
\newcommand{\MSPE}{\mathrm{MSPE}}
\newcommand{\Rpred}{R^2_{\mathrm{pred}}}

\date{}
\AtBeginDocument{}

\begin{document}

\def\spacingset#1{\renewcommand{\baselinestretch}
{#1}\small\normalsize} \spacingset{1}

\if0\blind
{
  \title{Structural Regularisation for Second-Order Function-on-Function Regression}
  \author{\normalsize Zhong Jing Yap \orcidlink{0009-0000-5599-8515} \qquad Dharini Pathmanathan\thanks{Corresponding author. Email: dharini@um.edu.my} \orcidlink{0000-0002-3279-4031} 
  \\
  \normalsize Institute of Mathematical Sciences, Faculty of Science \\
  \normalsize Universiti Malaya, Kuala Lumpur, Malaysia \\
  \\
  \normalsize Sophie Dabo-Niang \orcidlink{0000-0002-4000-6752} \\
  \normalsize University of Lille, CNRS, UMR 8524 -- Laboratoire Paul Painlevé \\
  \normalsize Inria-Datavers, F-59000 Lille, France \\
  \\
  \normalsize Han Lin Shang \orcidlink{0000-0003-1769-6430} \\
  \normalsize Department of Actuarial Studies and Business Analytics \\
  \normalsize Macquarie University, Sydney, Australia  
}
  \maketitle
} \fi

\if1\blind
{
\title{\bf}
} \fi

\bigskip

\begin{abstract}
Second-order function-on-function regression extends linear models by allowing quadratic and interaction effects of functional predictors on a functional response. However, representing these effects using spline bases can introduce a large number of coefficients, making estimation challenging. We propose a structural regularisation approach that uses separate spline basis dimensions for main and second-order effects, together with two-level ridge penalties. This allows second-order effects to use a coarser basis when appropriate, while retaining a finer representation for main effects. Cross-validation is used to select basis dimensions and penalties, and a stepwise procedure selects effects under strong heredity. We examine the method through a fixed-design conditional-risk decomposition and an orthogonal ridge comparison, which illustrate how approximation error, shrinkage and estimation variance contribute to estimation accuracy. We evaluate the proposed method in two simulation settings and two real-data applications involving ocean salinity and daily sap flow. The proposed method achieves the lowest mean prediction error in both real-data applications. \\

\end{abstract}

\newpage
\spacingset{1.5} 

\section{Introduction}\label{sec:intro}

Function-on-function regression (FoFR) studies the relationship of a functional response to one or more functional predictors, allowing associations across their respective domains. Linear FoFR has been studied using penalised basis expansions \citep{IvanescuEtAl2015} and signal compression \citep{LuoQi2017}, while nonlinear additive FoFR has also been considered \citep{KimEtAl2018}. In many applications, these relationships need not be purely additive. For instance, a quadratic effect allows the influence of a predictor at one point in its domain to depend on its values elsewhere, while an interaction describes the joint contribution of two functional predictors to the response. Such relationships are particularly relevant in environmental and ecological studies, where the functional response may be associated with several processes operating together. Second-order FoFR provides a flexible and interpretable framework for representing these effects, but their estimation poses challenges beyond those encountered in the linear FoFR framework.

A number of approaches have been proposed to address the estimation challenges of quadratic and interaction effects in functional regression. \citet{LuoQi2019} developed a signal compression method for FoFR with multiple functional predictors, accompanied by regularisation and model selection. For the quadratic model with a single functional predictor and a functional response, \citet{SunWang2020} developed estimation, prediction and testing procedures based on functional principal component regression. In a different direction, \citet{JinSunDu2023} formulated interaction FoFR in a reproducing kernel Hilbert space, estimating the functional effects through penalised least squares and establishing convergence results. These approaches use different representations and forms of regularisation to manage the complexity of second-order effects.

An established approach is to represent functional variables and coefficient functions through basis expansions, so that the regression can be expressed in finite-dimensional coordinates. \citet{Matsui2020} used this formulation with penalised likelihood for quadratic regression with a functional response. \citet{BeyaztasShang2021} considered multiple functional predictors and their quadratic and interaction effects, applying partial least squares (PLS) to compress the regression constructed from basis coordinates into a smaller number of latent components. This expansion is attractive because it represents the coefficient functions directly, makes the dimensions of their approximation spaces explicit, and permits estimation using familiar regularised multivariate regression methods.

A drawback of direct basis expansion is that the number of regression coordinates can grow rapidly for second-order terms. Under a tensor-product basis expansion, increasing the number of basis functions along a predictor argument enlarges a main-effect representation linearly but a second-order representation quadratically, an increase that can be substantial when several second-order effects are modelled. Thus, although basis expansion converts the functional regression model into a multivariate regression problem, it can also produce a high-dimensional problem. Dimension reduction methods, such as the PLS compression used by \citet{BeyaztasShang2021}, and coefficient penalisation address this difficulty, but neither removes the need to choose an appropriate approximation space for each effect.

The choice of basis resolution entails an approximation--estimation trade-off. Enlarging a second-order effect space permits a more detailed representation of its coefficient function, but also introduces additional directions whose estimation must be supported by the sample. If those directions contain little information relevant to prediction, a more restricted space can avoid unnecessary estimation uncertainty. Conversely, if they contain important features of the functional relationship, the same restriction may instead create substantial approximation error. Ridge penalisation moderates the estimation variability associated with additional directions, but it does not make the choice of approximation space trivial. In particular, changing the second-order resolution is generally not interchangeable with adjusting a single finite second-order ridge penalty. Since main and second-order effects need not have the same approximation requirements, controlling their resolutions separately provides a further regularisation choice. To control the growth in model complexity, we therefore restrict second-order representations to resolutions no finer than those of the main effects without assuming that second-order coefficient functions are generally smoother than main-effect coefficient functions.

Motivated by this trade-off, we propose a structurally regularised basis-expansion approach to second-order FoFR, hereafter SR, that treats the dimensions of the approximation spaces for main and second-order effects as separate modelling choices. Both types of effects are represented using B-splines, and the resulting multivariate regression is fitted by a two-level ridge estimator that allows different degrees of shrinkage for main and second-order coefficients. The proposed method combines order-specific basis resolution and differential ridge shrinkage in a direct regularised estimator, allowing both aspects of model complexity to be selected using cross-validation. We derive an exact fixed-design conditional-risk decomposition and examine the approximation--estimation trade-off through a simplified orthogonal ridge comparison.

We investigate the proposed method in two simulation settings and two real-data applications to assess prediction and estimation performance against existing methods and illustrate settings in which different second-order resolutions are favoured. Section~\ref{sec:method} introduces the second-order model and develops the estimation and selection methodology. Section~\ref{sec:theory} presents the theoretical properties, followed by simulations and real-data applications in Sections~\ref{sec:sim} and~\ref{sec:applications}, respectively. Section~\ref{sec:discussion} concludes and outlines possible extensions.

\section{Methodology}\label{sec:method}
\subsection{Second-order function-on-function regression}\label{sec:model}

Consider a functional response $Y_i(t)$ and $p$ functional predictors $X_{i1}(s),\ldots,X_{ip}(s)$ observed for each unit $i=1,\ldots,n$, where $s\in\mathcal S$ and $t\in\mathcal T$ denote points on compact predictor and response domains, respectively. A second-order FoFR model can be written as
\begin{equation}
Y_i(t)=\mu(t)+\sum_{a\in S_M}\int_{\mathcal S} X_{ia}(s)\beta_a(s,t)\dd s +\sum_{(a,b)\in S_I}\iint_{\mathcal S^2} X_{ia}(u)X_{ib}(v)\gamma_{ab}(u,v,t)\dd u\dd v+\varepsilon_i(t),
\label{eq:fofr}
\end{equation}
where $\mu(t)$ is the intercept function and $\varepsilon_i(t)$ is the regression error with mean zero. When \eqref{eq:fofr} is interpreted as a conditional-mean model, we assume $\mathbb E\{\varepsilon_i(t)\mid X_{i1},\ldots,X_{ip}\}=0$ for almost every $t$. The coefficient surface $\beta_a(s,t)$ describes the main effect of predictor $a$, while $\gamma_{ab}(u,v,t)$ describes a second-order effect. When $a=b$, this is a quadratic effect of one functional predictor; otherwise it is an interaction effect between two predictors. Throughout, second-order effects refer collectively to quadratic effects and interactions between distinct predictors. The index sets $S_M\subseteq\{1,\ldots,p\}$ and $S_I\subseteq\{(a,b):1\leq a\leq b\leq p\}$ specify which effects are present. We take the predictors to be centred, with any constant contribution from their products absorbed into $\mu(t)$. The predictors and response are assumed to be square-integrable on their respective domains, with $\beta_a\in L^2(\mathcal S\times\mathcal T)$ and $\gamma_{ab}\in L^2(\mathcal S^2\times\mathcal T)$.

We adopt a basis-expansion representation of the coefficient functions in \eqref{eq:fofr}, as in \citet{Matsui2020} and \citet{BeyaztasShang2021}. Approximating the coefficients by B-splines turns their integral contributions into ordinary regression terms, with tensor-product B-splines representing the second-order coefficients. Let $L_M$ denote the number of predictor basis functions for a main effect, $L_I$ the number in each predictor argument of a second-order effect, and $L_y$ the number for the response. An individual main effect then has $L_M L_y$ coefficient entries, whereas a second-order effect has $L_I^2L_y$ entries. 

As a result, although increasing $L_I$ permits a more detailed approximation of a second-order coefficient, it also adds regression terms that must be estimated. Section \ref{subsec:preprocess} shows how the spline representations lead to a finite-dimensional regression estimator.

\subsection{B-spline representation}\label{subsec:preprocess}
Let $\bm{\phi}_M(s)$ and $\bm{\phi}_I(s)$ denote basis vectors obtained by orthonormalising cubic B-spline spaces of dimensions $L_M$ and $L_I$ on the predictor domain, and let $\bm{\psi}(t)$ be an analogous orthonormalised $L_y$-dimensional basis on the response domain. We approximate a main-effect coefficient and a second-order coefficient, respectively, by
\begin{align}
\beta_a(s,t)&\approx\sum_{k=1}^{L_M}\sum_{r=1}^{L_y}b_{a,kr}\,\phi_{M,k}(s)\psi_r(t),\notag\\
\gamma_{ab}(u,v,t)&\approx\sum_{k=1}^{L_I}\sum_{\ell=1}^{L_I}\sum_{r=1}^{L_y}
g_{ab,k\ell r}\,\phi_{I,k}(u)\phi_{I,\ell}(v)\psi_r(t).
\label{eq:basis_surfaces}
\end{align}

Here $b_{a,kr}$ and $g_{ab,k\ell r}$ are the corresponding expansion coefficients, with $k$ and $\ell$ indexing predictor basis functions and $r$ indexing response basis functions. Substituting these expansions into \eqref{eq:fofr} shows that the predictors enter through the basis coordinates
\begin{equation*}
u^M_{ia,k}=\langle X_{ia},\phi_{M,k}\rangle,\qquad u^I_{ia,k}=\langle X_{ia},\phi_{I,k}\rangle.
\end{equation*}
The contribution of main effect $a$ is then $\sum_{k,r}u^M_{ia,k}b_{a,kr}\psi_r(t)$, while second-order effect $(a,b)$ contributes $\sum_{k,\ell,r}u^I_{ia,k}u^I_{ib,\ell}g_{ab,k\ell r}\psi_r(t)$.

Collecting the main-effect coordinates across units gives a matrix $\bm{Z}_M\in\mathbb R^{n\times d_M}$, where $d_M=|S_M|L_M$, while collecting the second-order product coordinates gives $\bm{Z}_I\in\mathbb R^{n\times d_I}$, where $d_I=|S_I|L_I^2$. Both matrices are centred across the training observations. Let $\bm{C}\in\mathbb R^{n\times L_y}$ contain the centred response coordinates in the $L_y$-dimensional spline representation. For a given collection of effects and basis dimensions, the approximation to \eqref{eq:fofr} is
\begin{equation}
 \bm{C}=\bm{Z}_M\bm{B}_M+\bm{Z}_I\bm{B}_I+\bm{E},
\label{eq:coordinate_model}
\end{equation}
where $\bm{B}_M\in\mathbb R^{d_M\times L_y}$ and $\bm{B}_I\in\mathbb R^{d_I\times L_y}$ are the coefficient matrices, and $\bm{E}\in\mathbb R^{n\times L_y}$ denotes the remaining error.

\subsection{Model estimation}\label{subsec:ridge}

Even with a moderate number of predictors, $\bm{Z}_I$ may have more columns than rows, making regularisation necessary to stabilise estimation. We adopt ridge penalisation to complement basis-resolution control by shrinking coefficient magnitudes within the selected approximation spaces rather than explicitly penalising the roughness of the coefficient functions. Given the different dimensions of the main and second-order representations and their potentially different contributions to the response, it is desirable to allow different degrees of shrinkage for the two types of effects. Separate penalties for main and interaction effects have previously been considered in scalar-on-function regression \citep{UssetStaicuMaity2016,FengZhangTong2022}, while group-regularised ridge regression permits distinct penalty weights for predefined groups of coefficients \citep{vandeWiel2016}. Following this principle, we impose separate ridge penalties on the main-effect coefficients and the coefficients of quadratic and pairwise interaction effects.

For given effect sets and basis dimensions, SR estimates all coefficients jointly by minimising

\begin{equation}
(\widehat{\bm{B}}_M,\widehat{\bm{B}}_I)
=\arg\min_{\bm{B}_M,\bm{B}_I}
\left\{
\frac1n\|\bm{C}-\bm{Z}_M\bm{B}_M-\bm{Z}_I\bm{B}_I\|_F^2
+\lambda\|\bm{B}_M\|_F^2
+\lambda\rho\|\bm{B}_I\|_F^2
\right\},
\label{eq:polar_ridge}
\end{equation}
where $\|\cdot\|_F$ denotes the Frobenius norm. The parameter $\lambda>0$ controls the overall strength of shrinkage, while $\rho>0$ determines the penalty weight assigned to second-order coefficients relative to main-effect coefficients. 

The estimator has a convenient form even when the number of basis products is large. Let $\bm{K}_\rho=\bm{Z}_M\bm{Z}_M^\top+\rho^{-1}\bm{Z}_I\bm{Z}_I^\top$. The minimiser is then
\begin{equation}
\widehat{\bm{B}}_M=\bm{Z}_M^\top(\bm{K}_\rho+n\lambda\bm{I}_n)^{-1}\bm{C},\qquad
\widehat{\bm{B}}_I=\rho^{-1}\bm{Z}_I^\top(\bm{K}_\rho+n\lambda\bm{I}_n)^{-1}\bm{C}.
\label{eq:dual}
\end{equation}

Here $\bm{I}_n$ denotes the $n\times n$ identity matrix. Since $\lambda,\rho>0$, the penalised minimiser is unique even if the regression design is rank deficient. The ridge parameters and basis dimensions can be tuned by cross-validation on the training sample.

\subsection{Model selection}
\label{subsec:selection}

In practice, not all main, quadratic and interaction effects need to be included in the regression model. To obtain a more parsimonious model for prediction, we adopt a stepwise procedure based on five-fold cross-validation, similar to the approach of \citet{LuoQi2019}.

For a given basis architecture $h=(L_M,L_I,L_y)$, the procedure begins with the full second-order model. At each step, candidate models are obtained by adding or removing one effect. We impose strong heredity \citep{BIEN2013}, so that a quadratic effect can be included only if its corresponding main effect is present, while an interaction requires both associated main effects. A change is accepted only if it improves the cross-validation error. The procedure is repeated for each candidate basis architecture, and the combination of architecture and selected effects yielding the lowest cross-validation error is retained. Further implementation details are provided in Appendix~\ref{app:stepwise}.

\section{Theoretical properties}\label{sec:theory}

This section examines how basis resolution and ridge penalisation contribute to the estimation error of SR. We first derive an exact conditional-risk decomposition under a fixed design and model specification, then use a simplified ridge comparison to illustrate the approximation--estimation trade-off involved in choosing the second-order resolution.

\subsection{Fixed-design conditional-risk decomposition}\label{subsec:fixed_risk}

Let $\bm{Y}\in\mathbb R^{n\times m}$ collect the observed responses on a common $m$-point grid and let $\mathcal X$ denote the complete set of original training predictor curves. Write $\bm{Y}=\bm{F}+\bm{\mathcal E}$, where $\bm{F}=\mathbb E(\bm{Y}\mid\mathcal X)$. Conditional on~$\mathcal X$,  assume the rows of $\bm{\mathcal E}$ have mean zero, zero cross-row covariance, and a common finite within-curve covariance matrix $\bm{\Sigma}$. All quantities that define the model specification, including the effect support, bases, design preprocessing and penalties $\lambda,\rho>0$, are fixed conditional on $\mathcal X$, without reference to the response errors.

Let $\bm{Z}=[\bm{Z}_M\;\bm{Z}_I]$ be the centred predictor-coordinate design, and
\begin{equation*}
\bm{P}_n=\frac{\mathbf1\mathbf1^\top}{n},\qquad
\bm{P}_Z=\operatorname{proj}\{\operatorname{col}(\bm{Z})\},\qquad
\bm{F}_c=(\bm{I}_n-\bm{P}_n)\bm{F}.
\end{equation*}
Let $\bm{B}_y\in\mathbb R^{m\times L_y}$ be the full-column-rank response spline evaluation matrix, with grid least-squares projector $\bm{P}_y=\bm{B}_y(\bm{B}_y^\top \bm{B}_y)^{-1}\bm{B}_y^\top$. With $\bm{K}_\rho$ as defined in Section~\ref{subsec:ridge}, the ridge smoother is
\begin{equation*}
\bm{H}=\bm{K}_\rho(\bm{K}_\rho+n\lambda \bm{I}_n)^{-1}.
\end{equation*}

The corresponding fitted response is $
\widehat{\bm{F}}=\bm{P}_n\bm{Y}+\bm{H}\bm{Y}\bm{P}_y
$.

\begin{proposition}[Conditional risk of SR under a fixed model specification]\label{prop:fixed_risk}
Under the preceding assumptions, define
\begin{equation*}
\|\bm{A}\|_{n,\bm{W}}^2=\frac1n\operatorname{tr}(\bm{A}\bm{W}\bm{A}^\top),\qquad
\bm{W}=\frac{\bm{I}_m}{m},\qquad
\sigma_W^2=\operatorname{tr}(\bm{W}\bm{\Sigma}),\qquad
\sigma_P^2=\operatorname{tr}(\bm{W}\bm{P}_y\bm{\Sigma}\bm{P}_y).
\end{equation*}
Then the mean-squared error in estimating the conditional-mean response at the observed training predictors satisfies the exact identity
\begin{align}
&\mathbb E\!\left[\|\widehat{\bm{F}}-\bm{F}\|_{n,\bm{W}}^2\mid\mathcal X\right]
\notag\\[-2pt]
={}&\underbrace{\|\bm{F}_c(\bm{I}_m-\bm{P}_y)\|_{n,\bm{W}}^2}_{\text{response-basis error}}
+\underbrace{\|(\bm{I}_n-\bm{P}_Z)\bm{F}_c\bm{P}_y\|_{n,\bm{W}}^2}_{\text{predictor-design lack of fit}}
+\underbrace{\|(\bm{P}_Z-\bm{H})\bm{F}_c\bm{P}_y\|_{n,\bm{W}}^2}_{\text{squared ridge shrinkage bias}}
+\underbrace{\frac{\sigma_W^2}{n}
   +\frac{\sigma_P^2}{n}\operatorname{tr}(\bm{H}^2)}_{\text{estimation variance}}.
\label{eq:polar_exact_risk}
\end{align}
\end{proposition}

The first three terms are orthogonal components of squared bias, arising from the response-basis restriction, predictor-design lack of fit at the observed training curves, and ridge shrinkage, respectively. The second term should not be interpreted as an $L^2$ approximation error for a continuous coefficient surface. The last two terms constitute the estimation variance from the unpenalised response mean and the centred ridge fit, with the latter depending on $\operatorname{tr}(\bm{H}^2)$. The identity does not require the true conditional mean to belong to the working second-order model. The simplified orthogonal comparison in the following subsection further illustrates how restricting the second-order resolution can reduce risk when the additional directions contain sufficiently weak signal.

\subsection{Approximation--estimation trade-off in second-order resolution}
\label{subsec:interaction_resolution_theory}

For one main effect, a predictor-domain basis of dimension $L_M$ gives $L_M$ regression columns, while one second-order effect with $L_I$ basis functions in each predictor argument gives $L_I^2$ ordered product columns. Classical spline approximation theory \citep{Schumaker2007} explains why richer spaces can represent more detailed coefficient surfaces, subject to smoothness and approximation-space conditions, but the number of regression columns does not directly determine estimation variance.

Changing $L_I$ changes the predictor design $\bm{Z}$ and potentially both $\bm{P}_Z$ and $\bm{H}$ in Proposition~\ref{prop:fixed_risk}. To illustrate this trade-off, consider a simplified nested orthogonal ridge regression setting.

Let $\bm{y}=\mu\bm{1}+\bm{Z}_f\bm{\theta}+\bm{\varepsilon}$, where $\bm{Z}_f^\top\bm{Z}_f=n\bm{I}_{d_f}$, $\bm{Z}_f^\top\bm{1}=0$, $\mathbb E\bm{\varepsilon}=0$ and $\operatorname{Cov}(\bm{\varepsilon})=\sigma^2\bm{I}_n$. Suppose a coarse model retains $d_c<d_f$ columns of $\bm{Z}_f$, comprising $d_M$ main-effect and $d_I$ second-order directions, where $d_c=d_M+d_I$, while a fine model includes $d_e=d_f-d_c$ additional orthogonal second-order directions. Both models use an unpenalised intercept and identical fixed penalties for their shared directions. The fine model minimises
\begin{equation*}
\frac1n\|\bm{y}-\mu_0\bm{1}-\bm{Z}_f\bm{b}\|_2^2+\bm{b}^\top\bm{D}_f\bm{b},
\end{equation*}
where $\bm{D}_f=\operatorname{diag}(\lambda\bm{I}_{d_M},\lambda\rho\bm{I}_{d_I},\lambda\rho\bm{I}_{d_e})$ and $\lambda,\rho>0$. The coarse model uses the corresponding restricted objective with penalty matrix $\bm{D}_c=\operatorname{diag}(\lambda\bm{I}_{d_M},\lambda\rho\bm{I}_{d_I})$.

Let $\bm{\theta}_{\mathrm{omit}}\in\mathbb R^{d_e}$ denote the true coefficients of the additional directions, and let $R_c$ and $R_f$ be the expected squared errors for the fitted conditional means, evaluated at the fixed training design and normalised by $n$. Standard orthogonal ridge calculations give
\begin{equation}
R_c-R_f=(2\omega-\omega^2)\|\bm{\theta}_{\mathrm{omit}}\|_2^2-\frac{\sigma^2\omega^2d_e}{n},\qquad \omega=(1+\lambda\rho)^{-1}.
\label{eq:orthogonal_comparison}
\end{equation}
Consequently, the coarse representation has smaller risk precisely when
\begin{equation}
\|\bm{\theta}_{\mathrm{omit}}\|_2^2<\frac{\sigma^2d_e}{n(1+2\lambda\rho)}.
\label{eq:orthogonal_threshold}
\end{equation}

The comparison shows that excluding additional directions can reduce risk when the signal they contain is sufficiently weak relative to their estimation variance. Stronger ridge shrinkage reduces the additional variance incurred by retaining these directions and hence the potential benefit of excluding them. Thus, changing basis resolution is generally not interchangeable with adjusting SR's single finite second-order ridge penalty because the retained and additional second-order directions share the same penalty. If the additional directions were assigned a separate penalty, the coarse representation could be recovered in the limit as this penalty tends to infinity. The infimum of the risk over this enlarged penalty family therefore cannot exceed the risk under exclusion, although improved prediction is not guaranteed when the additional penalty is selected empirically.

\section{Simulation studies}\label{sec:sim}

\subsection{Simulation design}\label{subsec:simdesign}

We examine two simulation settings. Simulation setting~1 uses the coefficient functions of \citet{BeyaztasShang2021} to provide an external benchmark. Simulation setting~2 retains the same predictor process but combines more localised main-effect coefficients with smoother second-order coefficients. The second setting allows us to investigate the usefulness of treating main and second-order representations separately.

For each unit $i$, let $V_{ik}$, $k=1,\ldots,(5+q)$, be independent zero-mean Gaussian processes, also independent across units, with covariance
\begin{equation}
\operatorname{Cov}\{V_{ik}(s),V_{ik}(s')\}=\exp\{-100(s-s')^2\}.
\label{eq:simulation_cov}
\end{equation}
To introduce dependence among the five functional predictors, we form
\begin{equation}
X_{ia}(s)=\frac{1}{\sqrt{q+1}}\sum_{\ell=0}^{q}V_{i,a+\ell}(s),
\qquad a=1,\ldots,5,\quad q\in\{2,4\},
\label{eq:simulation_predictors}
\end{equation}
where $a$ indexes predictors, $\ell$ indexes the offsets of the latent processes, and the two choices of $q$ are termed lag~2 and lag~4. Given the latent predictors, we generate the functional response from
\begin{equation}
\begin{aligned}
Y_i(t)={}&\sum_{a\in S_M}\int_0^1X_{ia}(s)\beta_a(s,t)\dd s
+\sum_{(a,b)\in S_I}\int_0^1\!\int_0^1X_{ia}(u)X_{ib}(v)
\gamma_{ab}(u,v,t)\dd u\dd v+\varepsilon_i(t).
\end{aligned}
\label{eq:simulation_fofr}
\end{equation}

The response is generated from the latent predictors $X_{ia}$, whereas the methods receive the contaminated observations
\begin{equation*}
X_{ia}^{\mathrm{obs}}(s_j)=X_{ia}(s_j)+\delta_{ia,j},\qquad \delta_{ia,j}\overset{\mathrm{iid}}{\sim}N(0,2^2).
\end{equation*}
The response errors satisfy $\varepsilon_i(t_j)\overset{\mathrm{iid}}{\sim}N(0,2^2)$, independently of the latent predictors and their measurement errors. Thus, both predictor measurement errors and response errors have variance $4$. Each generated dataset contains 100 training curves and 200 test curves, observed on a common grid of 100 equally spaced points in $[0,1]$. 

\paragraph{Simulation setting 1}

There are four nonzero main effects, corresponding to predictors 2--5, and three second-order effects. The coefficient surfaces are
\begin{align}
\beta_2(s,t)&=\exp\{-3(s-1)^2-5(t-0.5)^2\},\notag\\
\beta_3(s,t)&=\exp\{-5(s-0.5)^2-5(t-0.5)^2\}
+8\exp\{-5(s-1.5)^2-5(t-0.5)^2\},\notag\\
\beta_4(s,t)&=\sin(1.5\pi s)\sin(\pi t),\notag\\
\beta_5(s,t)&=\sqrt{st},\label{eq:simulation1_main}
\end{align}
with
\begin{align}
\gamma_{22}(u,v,t)&=5uv\sqrt t,\notag\\
\gamma_{34}(u,v,t)&=5\cos(\pi u)\sin(2\pi v)\cos(2\pi t),\notag\\
\gamma_{45}(u,v,t)&=\tfrac12\exp(u+2v-t).
\label{eq:simulation1_int}
\end{align}

\paragraph{Simulation setting~2}

This setting uses the main-effect coefficient shapes
\begin{align}
\overline\beta_1(s,t)&=3e^{-100(s-0.7)^2}\sin(2\pi t),&
\overline\beta_2(s,t)&=2\sin(4\pi s)e^{-t},\notag\\
\overline\beta_3(s,t)&=2.5e^{-50\{(s-0.35)^2+(t-0.4)^2\}},&
\overline\beta_4(s,t)&=2\sin(3\pi s)\cos(2\pi t),
\label{eq:simulation2_main}
\end{align}
and the second-order shapes
\begin{align}
\overline\gamma_{11}(u,v,t)&=uv\sqrt t,\notag\\
\overline\gamma_{23}(u,v,t)&=e^{-3(u+v-1)^2}\cos(\pi t),\notag\\
\overline\gamma_{34}(u,v,t)&=(u-0.5)(v-0.5)(1+t)
+0.75\sin(\pi u)\sin(\pi v)\sqrt t.
\label{eq:simulation2_int}
\end{align}

We use $\beta_a=c_M\overline\beta_a$ and $\gamma_{ab}=c_{ab}\overline\gamma_{ab}$, with constants calibrated separately for the two lag conditions using 5000 independent realisations of the latent predictors. The calibration targets a signal-to-noise ratio (SNR) of 0.5 and a second-order-to-main-effect variance ratio of 0.5. The three second-order contributions are scaled to have equal integrated variances, with their combined variance calculated from their sum to account for cross-covariances. Under the integrated-variance definition of SNR in \citet{LuoQi2019}, simulation settings~1 and~2 have SNRs of approximately 0.2 and 0.5, respectively.

\subsection{Competing methods and evaluation}
\label{subsec:simprotocol}

For each simulation setting and lag, we generate 100 independent datasets. We compare SR with the signal-compression (SC) method of \citet{LuoQi2019} and the PLS method of \citet{BeyaztasShang2021}. Each method is evaluated using main effects only (Main), all main and second-order effects (All), a selected variant (Select), and a fit using the true active effect sets (True).

For SR, the basis dimensions $L_M$, $L_I$ and $L_y$ are selected from $\{4,6,8,10,15\}$, subject to $L_I\leq L_M$. The basis dimensions and ridge penalties $(\lambda,\rho)$ are tuned using five-fold cross-validation. For $\lambda$, we consider 25 values given by $10^{-10}, 3\times10^{-10}, 10^{-9}, 3\times10^{-9}, \ldots, 10^2$. For $\rho$, we consider 15 values, following the same pattern from $10^{-3}$ to $10^3$, along with $10^4$ and $10^5$. The stepwise search is limited to 60 iterations, with a relative improvement tolerance of $10^{-6}$. For PLS, the predictor and response basis dimensions $(L_x,L_y)$ are selected from $\{4,6,8,10,15\}^2$ using five-fold cross-validation. The number of PLS components is chosen using a 50:50 training--validation split, while effect selection follows its original forward procedure. For SC, the predictor, second-order and response basis dimensions are fixed at $(L_x,L_I,L_y)=(40,20,40)$, with five-fold component tuning and stepwise effect selection.

Let $\eta_i(t)$ denote the noise-free regression signal, $Y_i(t)$ the observed response and $\widehat Y_i(t)$ its prediction. For $n_{\mathrm{test}}=200$ test curves observed at $m=100$ grid points, we compute
\begin{align}
\MSPE&=\frac{1}{n_{\mathrm{test}}m}\sum_{i=1}^{n_{\mathrm{test}}}\sum_{j=1}^{m}\{Y_i(t_j)-\widehat Y_i(t_j)\}^2,\notag\\
\mathrm{MSEE}&=\frac{1}{n_{\mathrm{test}}m}\sum_{i=1}^{n_{\mathrm{test}}}\sum_{j=1}^{m}\{\eta_i(t_j)-\widehat Y_i(t_j)\}^2.
\label{eq:simulation_metrics}
\end{align}
 Mean squared prediction error (MSPE) measures prediction error against the observed response, whereas mean squared estimation error (MSEE) measures error against the noise-free signal.

\subsection{Simulation results}\label{subsec:simresults}

Tables~\ref{tab:simulation_mspe} and~\ref{tab:simulation_msee} give the Monte Carlo means and standard deviations over the 100 independent replications per setting and lag.

\begingroup
\small
\renewcommand{\arraystretch}{1.02}
\setlength{\LTleft}{0pt}    
\setlength{\LTright}{0pt}   
\begin{longtable}{@{\extracolsep{\fill}}llcc@{}}
\caption{\small Mean squared prediction error (MSPE) against the observed response in the two simulation settings. Entries are Monte Carlo means (standard deviations) over 100 independent datasets per setting and lag. Bold values indicate the lowest mean error among the non-oracle specifications within each setting and lag.}
\label{tab:simulation_mspe}\\
\toprule
Method & Model & lag 2 & lag 4 \\
\midrule
\endfirsthead
\caption[]{\small (continued)}\\
\toprule
Method & Model & lag 2 & lag 4 \\
\midrule
\endhead
\midrule
\multicolumn{4}{r}{\footnotesize\textit{Continued on next page}}\\
\endfoot
\bottomrule
\endlastfoot
\multicolumn{4}{l}{\hspace{-.1in}\textit{Simulation setting~1}} \\
SR  & Main   & 4.5072 (0.0986) & 4.6219 (0.1381) \\
SR  & All    & 4.3528 (0.0714) & 4.3340 (0.0716) \\
SR  & Select & 4.3619 (0.0724) & 4.3488 (0.0766) \\
SR  & True   & 4.3338 (0.0644) & 4.3315 (0.0768) \\
\addlinespace[2pt]
SC  & Main   & 4.4533 (0.0893) & 4.5612 (0.1242) \\
SC & All & \textbf{4.3200} (0.0679) & \textbf{4.2987} (0.0675) \\
SC  & Select & 4.3361 (0.0766) & 4.3286 (0.0811) \\
SC  & True   & 4.2991 (0.0670) & 4.2861 (0.0638) \\
\addlinespace[2pt]
PLS & Main   & 4.4789 (0.0959) & 4.5880 (0.1244) \\
PLS & All    & 4.4091 (0.0872) & 4.3810 (0.1060) \\
PLS & Select & 4.4001 (0.0854) & 4.3479 (0.0903) \\
PLS & True & 4.2966 (0.0639) & 4.2850 (0.0734) \\
\addlinespace[2pt]
\midrule
\multicolumn{4}{l}{\hspace{-.1in}\textit{Simulation setting~2}} \\
SR  & Main   & 5.2483 (0.1588) & 5.1317 (0.1370) \\
SR & All & \textbf{4.9677} (0.1076) & \textbf{4.7797} (0.0887) \\
SR  & Select & 4.9739 (0.1088) & 4.7908 (0.0958) \\
SR & True & 4.9120 (0.1072) & 4.7803 (0.0931) \\
\addlinespace[2pt]
SC  & Main   & 5.3798 (0.1886) & 5.2750 (0.1847) \\
SC  & All    & 5.2541 (0.1255) & 5.0601 (0.1051) \\
SC  & Select & 5.2824 (0.1871) & 5.0538 (0.2108) \\
SC  & True   & 4.9728 (0.1139) & 4.8280 (0.0886) \\
\addlinespace[2pt]
PLS & Main   & 5.3200 (0.1750) & 5.1839 (0.1639) \\
PLS & All    & 5.7304 (0.1515) & 5.5429 (0.1718) \\
PLS & Select & 5.6518 (0.1718) & 5.3003 (0.1875) \\
PLS & True   & 5.3490 (0.1736) & 5.1116 (0.1619) \\
\end{longtable}
\endgroup

\begin{table}[!htb]
\centering
\caption{\small Mean squared estimation error (MSEE) against the noise-free signal in the two simulation settings. Entries are Monte Carlo means (standard deviations) over 100 independent datasets per setting and lag. Bold values indicate the lowest mean error among the non-oracle specifications within each setting and lag.}
\label{tab:simulation_msee}
\small
\renewcommand{\arraystretch}{1.12}
\begin{tabular*}{\textwidth}{@{\extracolsep{\fill}}llcc@{}}
\toprule
Method & Model & lag 2 & lag 4 \\
\midrule
\multicolumn{4}{l}{\hspace{-.1in}{\textit{Simulation setting~1}}} \\
SR & Main & 0.5116 (0.0842) & 0.6126 (0.1231) \\
SR & All & 0.3564 (0.0561) & 0.3248 (0.0510) \\
SR & Select & 0.3653 (0.0574) & 0.3397 (0.0598) \\
SR & True & 0.3371 (0.0495) & 0.3223 (0.0592) \\
\addlinespace[2pt]
SC & Main & 0.4578 (0.0789) & 0.5512 (0.1096) \\
SC & All & \textbf{0.3235} (0.0525) & \textbf{0.2891} (0.0484) \\
SC & Select & 0.3398 (0.0600) & 0.3197 (0.0607) \\
SC & True & 0.3035 (0.0538) & 0.2770 (0.0463) \\
\addlinespace[2pt]
PLS & Main & 0.4830 (0.0809) & 0.5790 (0.1093) \\
PLS & All & 0.4123 (0.0814) & 0.3731 (0.0901) \\
PLS & Select & 0.4046 (0.0790) & 0.3390 (0.0716) \\
PLS & True & 0.3001 (0.0504) & 0.2766 (0.0527) \\
\addlinespace[2pt]
\midrule
\multicolumn{4}{l}{\hspace{-.1in}{\textit{Simulation setting~2}}} \\
SR & Main & 1.2484 (0.1435) & 1.1300 (0.1365) \\
SR & All & \textbf{0.9699} (0.0976) & \textbf{0.7779} (0.0884) \\
SR & Select & 0.9763 (0.1006) & 0.7883 (0.0953) \\
SR & True & 0.9161 (0.0968) & 0.7774 (0.0919) \\
\addlinespace[2pt]
SC & Main & 1.3806 (0.1778) & 1.2749 (0.1881) \\
SC & All & 1.2536 (0.1133) & 1.0579 (0.0975) \\
SC & Select & 1.2831 (0.1728) & 1.0519 (0.2056) \\
SC & True & 0.9751 (0.1024) & 0.8250 (0.0745) \\
\addlinespace[2pt]
PLS & Main & 1.3179 (0.1645) & 1.1833 (0.1622) \\
PLS & All & 1.7301 (0.1438) & 1.5429 (0.1666) \\
PLS & Select & 1.6534 (0.1646) & 1.2987 (0.1885) \\
PLS & True & 1.3517 (0.1614) & 1.1097 (0.1598) \\
\bottomrule
\end{tabular*}
\end{table}

In simulation setting~1, SC Select achieves the lowest mean MSPE and MSEE among the selected models at both lags. SC All also outperforms SR All and achieves the lowest errors among the non-oracle specifications. SR Select outperforms PLS Select at lag 2, while their results are nearly identical at lag 4. When the true active effects are supplied, PLS True yields marginally lower errors than SC True, while SR True has the highest errors among the three. In setting 2, SR Select achieves the lowest errors among the selected models at both lags, outperforming both SC Select and PLS Select. Nevertheless, SR All achieves slightly lower errors and gives the lowest errors among the non-oracle specifications. SR True also achieves the lowest errors among the true-support models. In setting~2 at lag~2, PLS True yields slightly higher errors than PLS Main and generally selects a smaller predictor basis dimension (Table~\ref{tab:pls_basis_sim}). The common predictor basis dimension in PLS creates a compromise between adequately representing the localised main-effect coefficients and controlling the quadratic growth of the second-order feature dimension, for which finer resolutions offer comparatively little approximation benefit.

Table~\ref{tab:basis_selection} shows that SR Select most frequently chooses $(L_M,L_I)=(4,4)$ in setting 1, whereas $(8,4)$ is the most common choice in setting 2. In the latter setting, finer main-effect bases are generally preferred, consistent with its localised and oscillatory main effects and comparatively smooth second-order effects. 

Further details of the selected basis dimensions across all SR and PLS specifications are reported in Tables~\ref{tab:sr_basis_sim} and~\ref{tab:pls_basis_sim}. SR Select also achieves errors close to those of SR All, indicating that effect selection can simplify the model with little loss of predictive accuracy. The effect-selection frequencies and summary selection statistics are reported in Tables~\ref{tab:selection_sim1}--\ref{tab:selection_summary}. Compared with SC, SR achieves higher true-positive rates at the expense of higher false-positive rates, whereas SR achieves higher true-positive rates and lower false-positive rates than PLS across both effect orders. Together, these findings illustrate how SR adapts its approximation resolutions to different regression structures. 

The average elapsed times for model selection over the first four replications of each simulation configuration were approximately 100, 7 and 1193 seconds for SR Select, SC Select and PLS Select, respectively. Architecture searches for SR and PLS used four parallel workers, whereas SC used a fixed basis configuration.

\begin{table}[!htb]
\centering
\caption{\small Basis-resolution selection for SR Select over 100 replications per setting and lag. Counts are reported out of 100 replications, with the modal pair's count shown in parentheses.}
\label{tab:basis_selection}
\small
\tabcolsep 0.5in
\begin{tabular}{@{}lccc@{}}
\toprule
Setting & lag & Modal $(L_M,L_I)$(count) & Frequency of $L_M>L_I$ \\
\midrule
1 & 2 & $(4,4)$ (72) & 23 \\
1 & 4 & $(4,4)$ (71) & 21 \\
2 & 2 & $(8,4)$ (43) & 92 \\
2 & 4 & $(8,4)$ (36) & 95 \\
\bottomrule
\end{tabular}
\end{table}

\section{Real-data applications}\label{sec:applications}

We also evaluate SR against SC and PLS on two real datasets under Main, All and Select specifications. The same 100 random training and test partitions are used for all methods within each application. Prediction accuracy is assessed from the held-out response curves using MSPE and predictive $R^2$, denoted $\Rpred$ and defined by
\begin{equation}
\Rpred=1-\frac{\displaystyle\sum_{i=1}^{n_{\mathrm{test}}}\sum_{j=1}^{m}\{Y_i(t_j)-\widehat Y_i(t_j)\}^2}{\displaystyle\sum_{i=1}^{n_{\mathrm{test}}}\sum_{j=1}^{m}\{Y_i(t_j)-\overline Y_{\mathrm{tr}}(t_j)\}^2},
\label{eq:predictive_r2}
\end{equation}
where $\overline Y_{\mathrm{tr}}(t_j)$ denotes the mean response at $t_j$ computed from the training sample.

The pointwise root mean squared error (RMSE) at response location $t_j$ is defined as
\begin{equation}
\operatorname{RMSE}(t_j)
=\sqrt{
\frac{1}{R}\sum_{r=1}^{R}
\frac{1}{n_{\mathrm{test}}}
\sum_{i=1}^{n_{\mathrm{test}}}
\{Y_i^{(r)}(t_j)-\widehat Y_i^{(r)}(t_j)\}^2},
\label{eq:pointwise_rmse}
\end{equation}
where $R=100$ is the number of partitions and $\textsuperscript{(r)}$ identifies the observations and predictions in partition~$r$.

For SR, $L_M$ and $L_y$ are selected from $\{6,10,15,20\}$. For All and Select, the second-order basis dimension $L_I$ is additionally selected from $\{4,6,8,10,12,14,16,18,20\}$, subject to $L_I\leq L_M$. Ridge tuning and effect selection follow the simulation protocol, using the same penalty grids, iteration limit and relative improvement tolerance. For PLS, $(L_x,L_y)$ are selected from $\{6,10,15,20\}^2$ using cross-validation, together with its original component and effect-selection procedures. SC uses fixed basis dimensions $(L_x,L_I,L_y)=(40,20,40)$, with its original component tuning and stepwise selection procedures. The selected basis dimensions for SR and PLS in both applications are summarised in Tables~\ref{tab:sr_basis_app} and~\ref{tab:pls_basis_app}.

\subsection{Hawaii Ocean data}\label{subsec:ocean}

\begin{figure}[!htb]
\centering
\includegraphics[width=\linewidth]{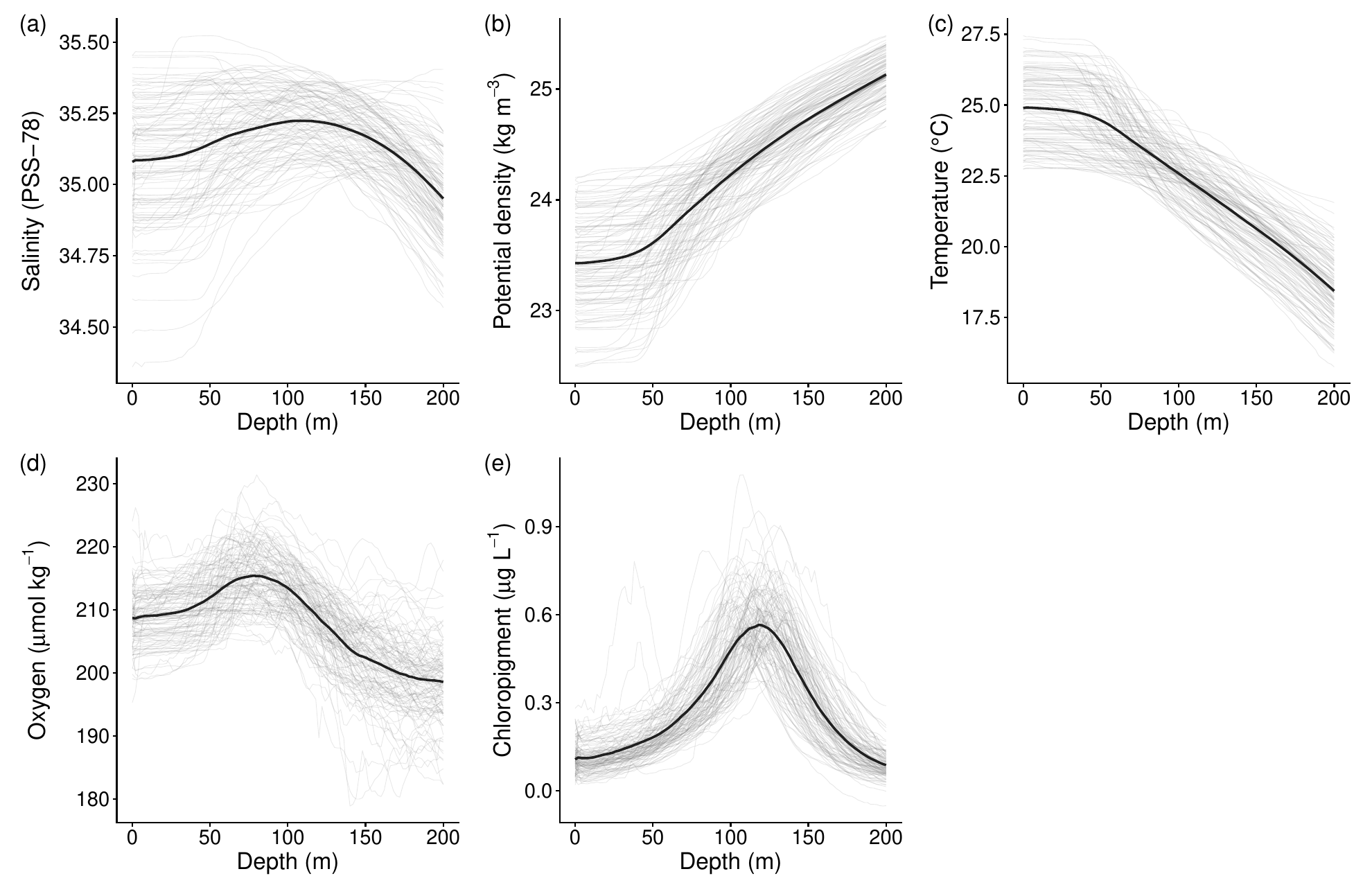}
\caption{\small Observed Hawaii Ocean profiles. Panels (a)--(e) display salinity, potential density, temperature, oxygen and chloropigment, respectively. Grey curves represent individual profiles, and the black curves show the corresponding sample means.}
\label{fig:ocean_curves}
\end{figure}

The Hawaii Ocean dataset \citep{KarlLukas1996}, available in the \texttt{FRegSigCom} \Rlogo\ package \citep{FRegSigCom}, comprises 116 oceanographic profiles, with salinity as the functional response and potential density, temperature, oxygen and chloropigment as the four functional predictors. Each profile is observed on a common grid of 101 depth points spanning 0 to 200 m. The observed curves are displayed in Figure~\ref{fig:ocean_curves}.

For each of 100 random partitions, 90 profiles are used for training and 26 for testing. Table~\ref{tab:ocean} shows that SR Select achieves the lowest mean test MSPE among all methods. For SR, including second-order effects reduces prediction error relative to the main-effects model, while the further improvement from All to Select demonstrates the predictive benefit of effect selection in this application. Salinity, potential density and temperature at corresponding depths are closely related through the seawater equation of state \citep{ROQUET201529}, which helps explain the high predictive $R^2$ obtained even by SR Main. All three methods consistently select potential density and temperature as main effects but differ in their selected second-order effects. SR Select retains only these two main effects and the temperature quadratic effect in every partition. SC Select generally also includes the potential density quadratic effect and the density--temperature interaction, whereas PLS Select primarily retains the latter two second-order effects. The corresponding effect-selection frequencies are reported in Table~\ref{tab:selection_ocean}.

\begin{table}[!htb]
\centering
\caption{\small Held-out prediction accuracy for Hawaii Ocean. Salinity is reported on the practical salinity scale (PSS-78), and MSPE entries are multiplied by $10^5$. SD denotes the standard deviation across partitions. Boldface indicates the lowest mean, SD and median MSPE and the highest mean predictive $R^2$.}
\label{tab:ocean}
\small
\begin{tabular*}{\textwidth}{@{\extracolsep{\fill}}lcccc@{}}
\toprule
& \multicolumn{3}{c}{MSPE $\times 10^5$} & \\
\cmidrule(lr){2-4}
Method & Mean & SD & Median & Mean $\Rpred$ \\
\midrule
SR Main & 11.2424 & 2.0598 & 11.0856 & 0.9949 \\
SR All & 5.6559 & 1.4310 & 5.3450 & 0.9974 \\
SR Select & \textbf{0.8891} & \textbf{0.3873} & \textbf{0.7503} & \textbf{0.9996} \\
\addlinespace[5pt]
SC Main & 27.5771 & 7.4382 & 26.0714 & 0.9873 \\
SC All & 23.0726 & 7.5118 & 20.8112 & 0.9894 \\
SC Select & 19.8745 & 7.7829 & 17.1025 & 0.9908 \\
\addlinespace[5pt]
PLS Main & 21.4475 & 9.4026 & 20.8821 & 0.9901 \\
PLS All & 21.4108 & 4.4446 & 21.0771 & 0.9903 \\
PLS Select & 3.3025 & 1.2066 & 2.9921 & 0.9985 \\
\bottomrule
\end{tabular*}
\end{table}

Using the same computational protocol as in the simulation study, the average computing times for SR Select, SC Select and PLS Select were approximately 105, 5 and 169 seconds, respectively.

\begin{figure}[!htb]
\centering
\includegraphics[width=0.7\linewidth]{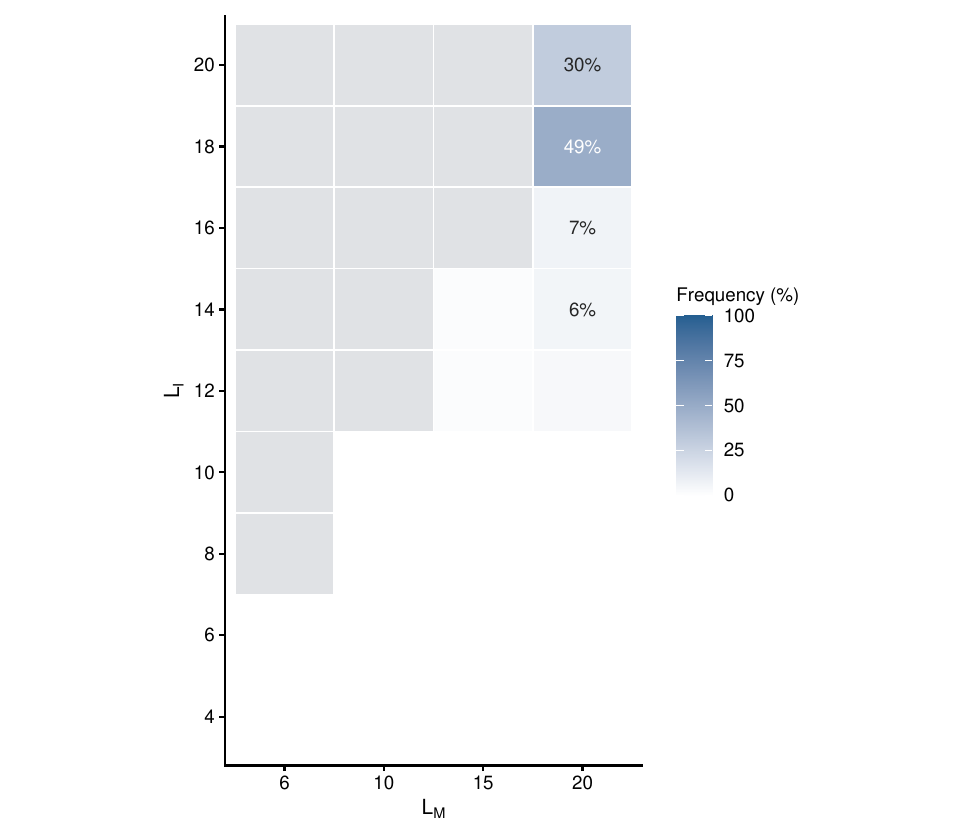}
\caption{\small Selection frequencies of the main-effect and second-order basis dimensions $(L_M,L_I)$ for SR Select over the 100 Hawaii Ocean partitions. Grey cells denote inadmissible combinations with $L_I>L_M$. Frequencies below 5\% are unlabelled.}
\label{fig:ocean_architecture}
\end{figure}

The architecture frequencies in Figure~\ref{fig:ocean_architecture} show that SR Select most frequently chooses $(L_M,L_I)=(20,18)$, selected in 49 of the 100 partitions.

\begin{figure}[!htb]
\centering
\includegraphics[width=0.8\linewidth]{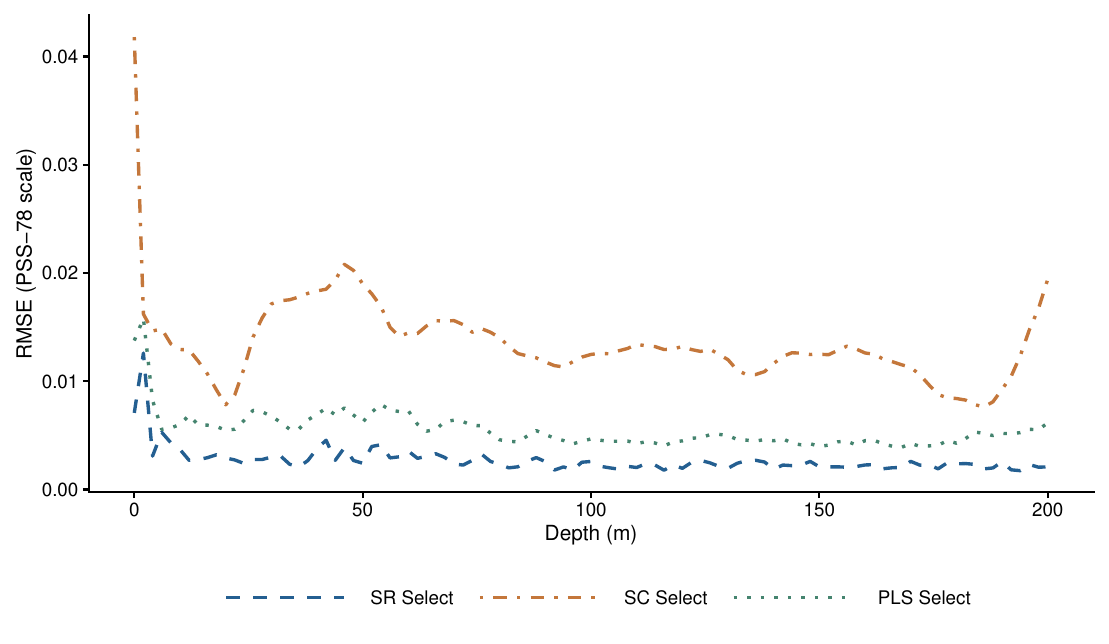}
\caption{\small Pointwise held-out RMSE for SR Select (blue dashed line), SC Select (orange dot-dash line) and PLS Select (teal dotted line) across response depth for the Hawaii Ocean data.}
\label{fig:ocean_pointwise}
\end{figure}

\begin{figure}[!htb]
\centering
\includegraphics[width=0.8\linewidth]{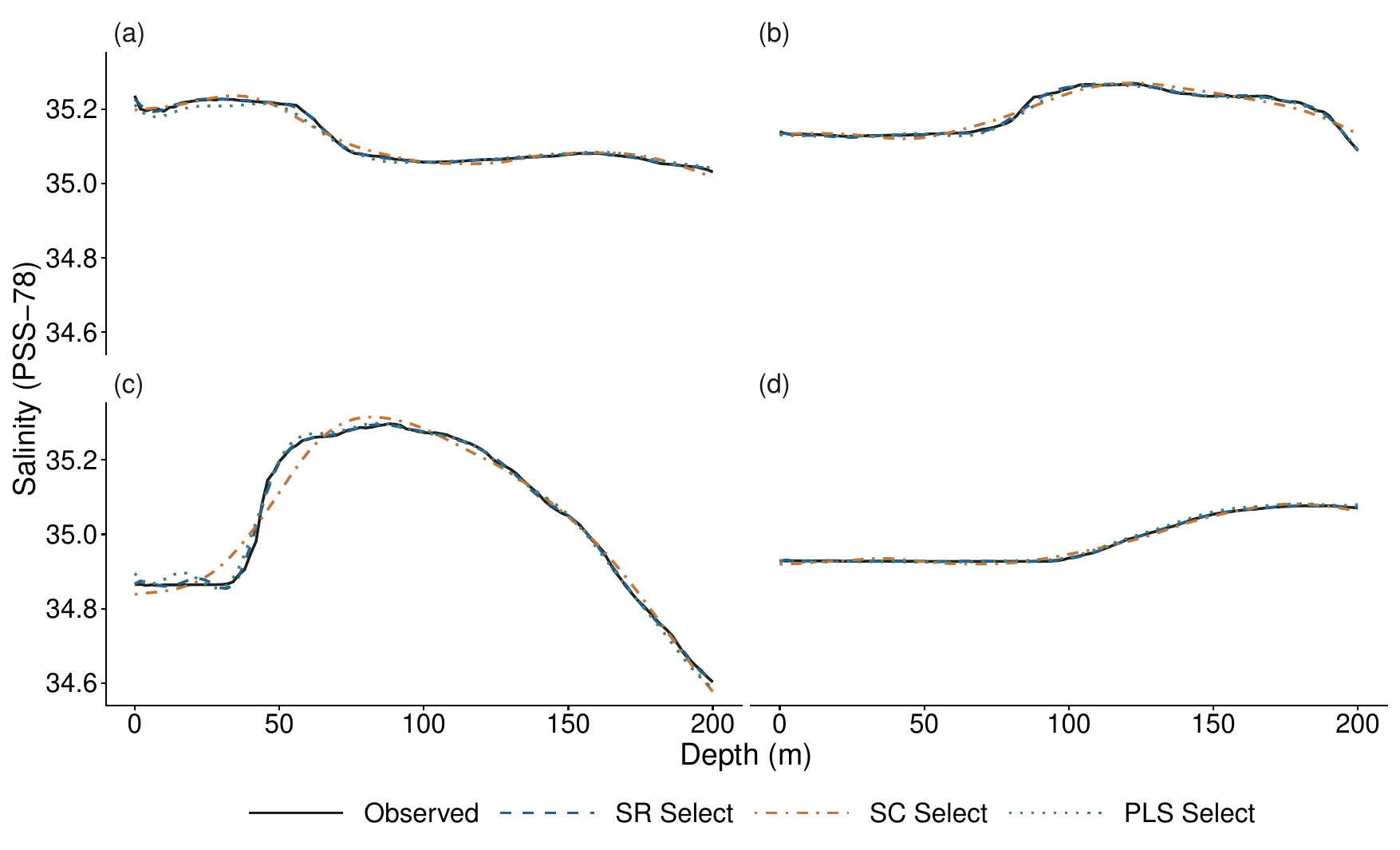}
\caption{\small Observed (black solid line) and fitted salinity profiles of SR Select (blue dashed line), SC Select (orange dot-dash line) and PLS Select (teal dotted line) for four held-out observations. Panels (a)--(d) show a decreasing profile, one that rises gradually and then declines, one with a pronounced peak and a large salinity range, and one that rises late in depth, respectively. Salinity is reported on the practical salinity scale (PSS-78).}
\label{fig:ocean_predictions}
\end{figure}

The pointwise RMSE curves in Figure~\ref{fig:ocean_pointwise} show that SR Select produces lower prediction errors throughout the observed depth range. The held-out profiles in Figure~\ref{fig:ocean_predictions} show that all three methods closely reproduce the vertical structure of salinity, with more noticeable differences in regions where salinity changes rapidly with depth. 

\begin{figure}[!htb]
\centering
\includegraphics[width=\linewidth]{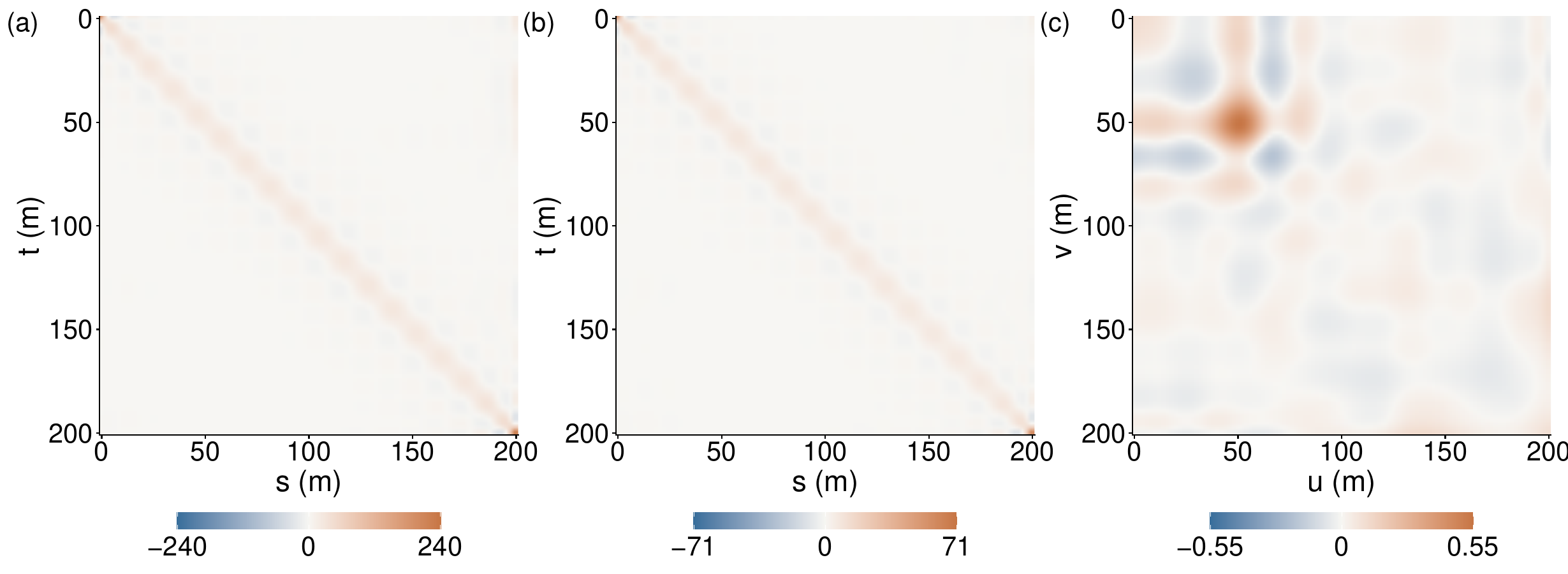}
\caption{\small Estimated SR Select coefficients from Hawaii Ocean partition 51, shown as an illustrative fit using the modal architecture $(L_M,L_I,L_y)=(20,18,20)$. The coefficients are back-transformed to the original predictor scales. Panels (a) and (b) show the potential density and temperature main-effect surfaces, respectively. Panel (c) shows the temperature quadratic coefficient at response depth $t=50$~m.}
\label{fig:ocean_coeff}
\end{figure}

For the SR Select fit, the estimated coefficient functions in Figure~\ref{fig:ocean_coeff} exhibit predominantly positive bands near the diagonal for both potential density and temperature, consistent with their largely concurrent associations with salinity. Approximating such localised diagonal structure using tensor-product spline surfaces requires relatively fine bases, consistent with the frequent selection of $L_M=20$. The quadratic temperature coefficient, represented by the symmetric minimum-norm ridge solution (see Appendix~\ref{app:polar_identifiability}), contains a localised positive region near $u=v=50$ m at response depth $t=50$ m. This represents a nonlinear component of the fitted temperature--salinity relationship involving temperature variations at nearby depths, beyond the contribution of the linear temperature effect.

\FloatBarrier

\subsection{Daily sap flow curves}\label{subsec:sap}

\begin{figure}[!htb]
\centering
\includegraphics[width=0.8\linewidth]{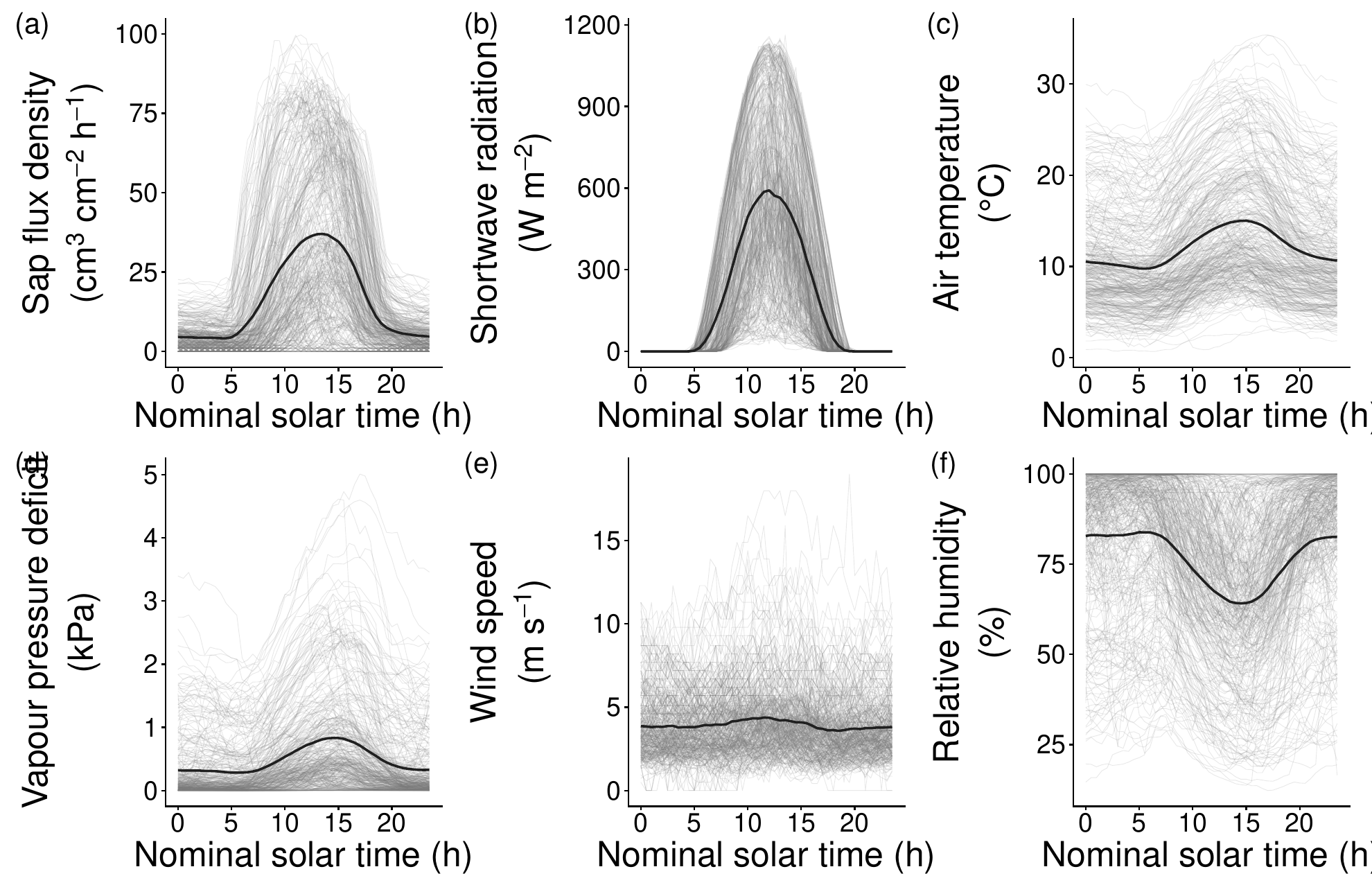}
\caption{\small Observed daily curves in the sap flow application. Panels (a)--(f) display sap flux density, incoming shortwave radiation, air temperature, vapour pressure deficit, wind speed and relative humidity, respectively. Grey curves represent individual days, and the black curves show the corresponding sample means. Time denotes nominal solar time.}
\label{fig:sap_curves}
\end{figure}

The second application uses sap flux density measured for \emph{Eucalyptus rubida} at the Australian SAPFLUXNET site AUS\_WOM \citep{Poyatos2021}. The functional predictors are the daily trajectories of incoming shortwave radiation, air temperature, vapour pressure deficit, wind speed and relative humidity. We use 358 complete days from 2013, each represented by 48 nominal half-hourly positions in solar time. Figure~\ref{fig:sap_curves} shows the daily functional observations.

To evaluate the reconstruction of individual unobserved daily sap flow curves from their corresponding environmental trajectories, we use 100 random partitions, each containing 286 training and 72 test days. Table~\ref{tab:sap} shows that SR Select achieves the lowest mean test MSPE among all methods. For SR, including second-order effects improves prediction over the main-effects model, with a further reduction in error obtained through effect selection.
\begin{table}[!htb]
\centering
\caption{\small Held-out prediction accuracy for daily sap flow over 100 partitions. MSPE is expressed in $(\mathrm{cm}^3\,\mathrm{cm}^{-2}\,\mathrm{h}^{-1})^2$. SD denotes standard deviation across partitions. Boldface indicates the lowest mean, SD and median MSPE and the highest mean predictive $R^2$.}
\label{tab:sap}
\small
\begin{tabular*}{\textwidth}{@{\extracolsep{\fill}}lcccc@{}}
\toprule
& \multicolumn{3}{c}{MSPE} & \\
\cmidrule(lr){2-4}
Method & Mean & SD & Median & Mean $\Rpred$ \\
\midrule
SR Main & 17.4305 & \textbf{2.5981} & 17.3825 & 0.9382 \\
SR All & 15.1408 & 3.2341 & 14.5524 & 0.9465 \\
SR Select & \textbf{13.9703} & 3.4266 & \textbf{13.2399} & \textbf{0.9508} \\
\addlinespace[2pt]
SC Main & 21.0766 & 2.8994 & 20.9764 & 0.9251 \\
SC All & 20.0789 & 3.8916 & 19.6444 & 0.9288 \\
SC Select & 21.1537 & 5.5139 & 20.2282 & 0.9254 \\
\addlinespace[2pt]
PLS Main & 20.0567 & 3.2005 & 19.7634 & 0.9288 \\
PLS All & 21.1975 & 5.2169 & 19.9838 & 0.9248 \\
PLS Select & 19.7428 & 3.4482 & 19.7945 & 0.9299 \\
\bottomrule
\end{tabular*}
\end{table}
The corresponding average computing times for SR Select, SC Select and PLS Select were approximately 356, 17 and 530 seconds, respectively.

\begin{figure}[!htb]
\centering
\includegraphics[width=0.6\linewidth]{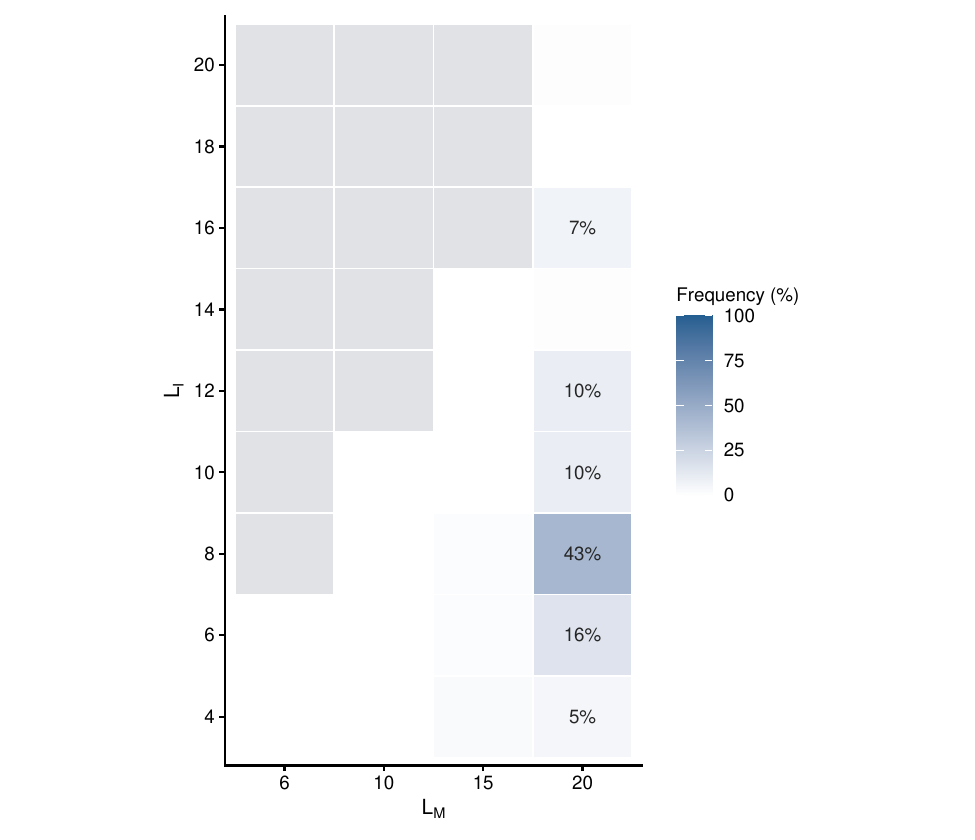}
\caption{\small Selection frequencies of the main-effect and second-order basis dimensions $(L_M,L_I)$ for SR Select over the 100 sap flow partitions. Grey cells denote inadmissible combinations with $L_I>L_M$. Frequencies below 5\% are unlabelled.}
\label{fig:sap_architecture}
\end{figure}

All three methods consistently select radiation, air temperature, vapour pressure deficit and relative humidity as main effects, while wind speed is rarely retained. For the second-order effects, SR Select frequently retains interactions between radiation and each of temperature, vapour pressure deficit and relative humidity. SC Select primarily favours the quadratic effect of vapour pressure deficit and its interaction with temperature, whereas PLS Select frequently retains radiation $\times$ temperature and vapour pressure deficit $\times$ relative humidity interactions. The corresponding effect-selection frequencies are reported in Table~\ref{tab:selection_sap}. The architecture frequencies in Figure~\ref{fig:sap_architecture} show that SR Select generally chooses a smaller second-order basis than the main-effect basis.

\begin{figure}[!htb]
\centering
\includegraphics[width=0.64\linewidth]{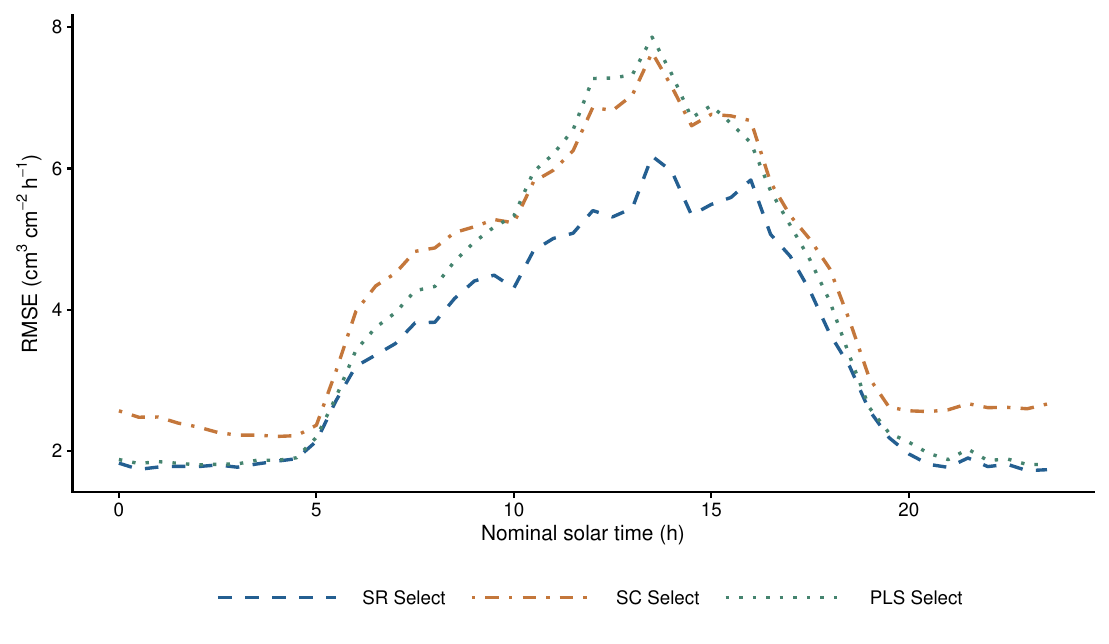}
\caption{\small Pointwise held-out RMSE for SR Select (blue dashed line), SC Select (orange dot-dash line) and PLS Select (teal dotted line) across nominal solar time.}
\label{fig:sap_pointwise}
\end{figure}

\begin{figure}[!htb]
\centering
\includegraphics[width=0.8\linewidth]{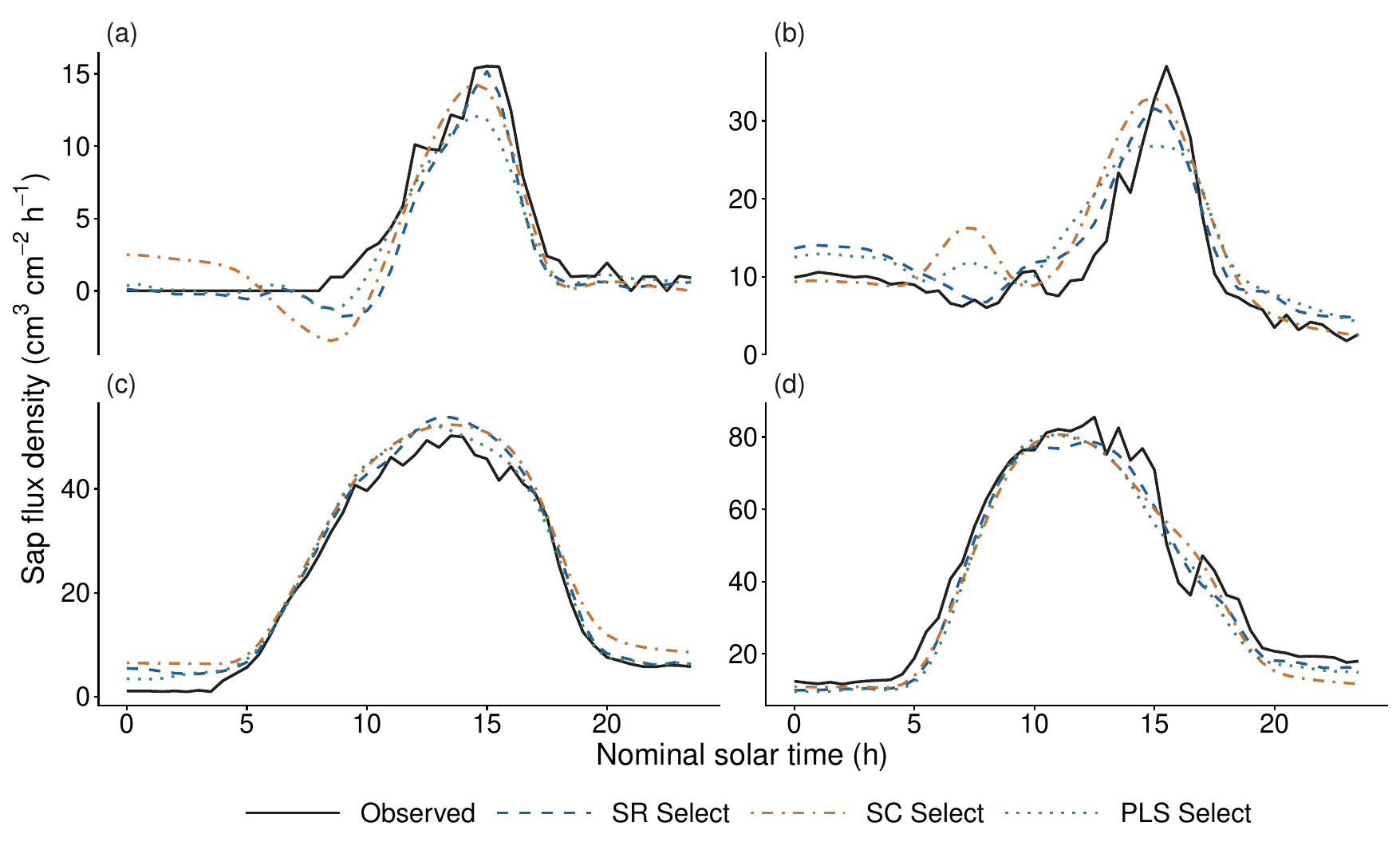}
\caption{\small Observed (black solid line) and predicted daily sap flux density by SR Select (blue dashed line), SC Select (orange dot-dash line) and PLS Select (teal dotted line) for four held-out days. Panels (a)--(d) correspond to 18 June 2013 with low variation, 28 April 2013 with near-typical mean flow, 17 November 2013 with upper-quartile mean flow and 27 November 2013 with a high-amplitude daily response, respectively.}
\label{fig:sap_predictions}
\end{figure}

The pointwise RMSE curves in Figure~\ref{fig:sap_pointwise} show that prediction errors increase during the daytime, particularly around the period of elevated sap flux. SR Select generally maintains lower or comparable errors throughout the day, with the largest reductions occurring during daylight hours. The representative predictions in Figure~\ref{fig:sap_predictions} show that the methods generally reproduce the daily increase and subsequent decline in sap flux density, although rapid fluctuations and irregular peaks remain more difficult to capture.

\begin{figure}[!htb]
\centering
\includegraphics[width=0.8\linewidth]{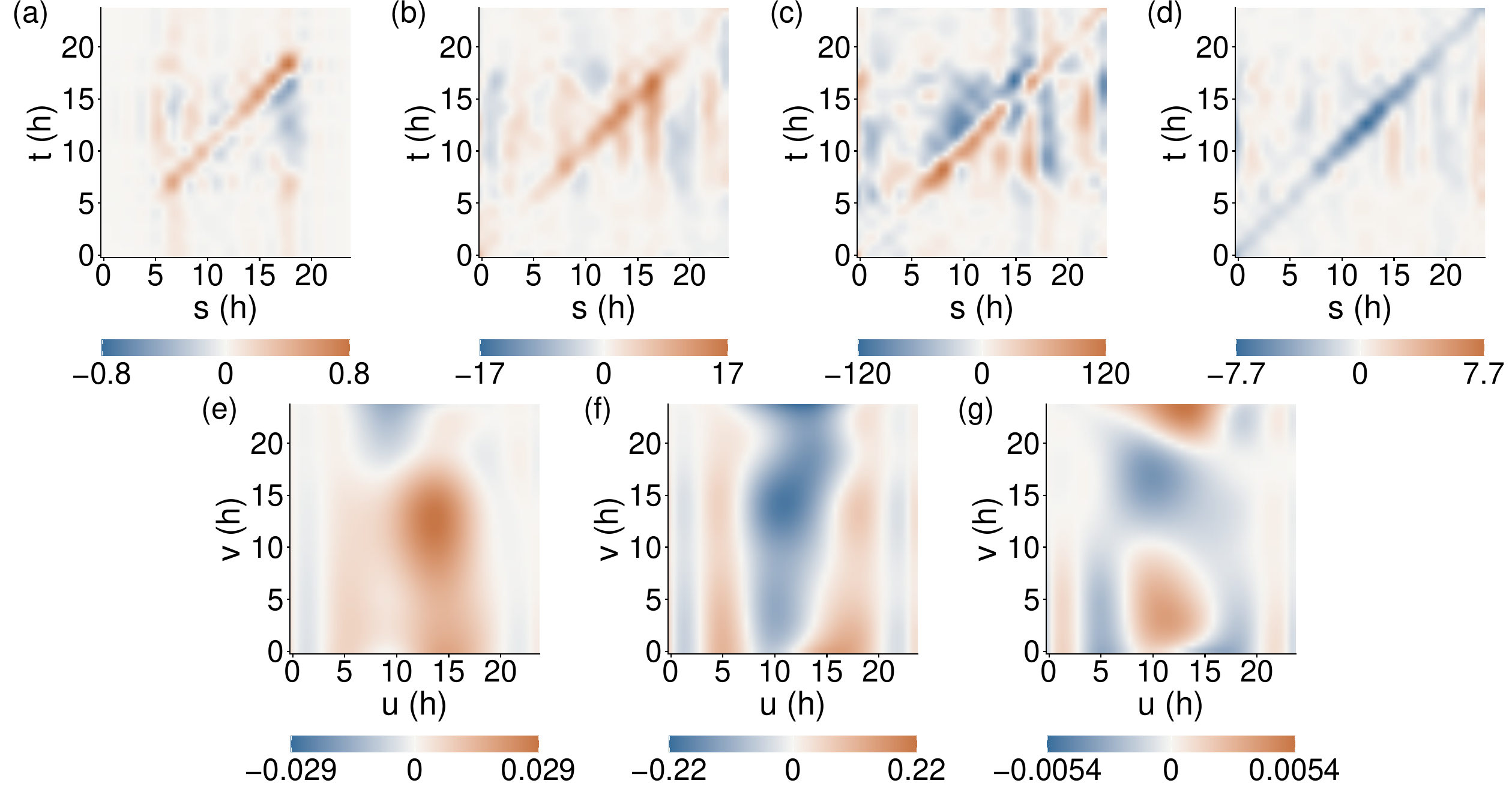}
\caption{\small Estimated SR Select coefficients from sap flow partition 53, corresponding to the median MSPE among partitions selecting the modal architecture $(L_M,L_I,L_y)=(20,8,20)$. The coefficients are back-transformed to the original predictor scales. Panels (a)--(d) show the main effects of radiation, air temperature, vapour pressure deficit and relative humidity. Panels (e)--(g) show radiation interactions with temperature, vapour pressure deficit and relative humidity at $t=14{:}00$ nominal solar time. For the interaction surfaces, $u$ denotes radiation time and $v$ the time of the interacting predictor.}
\label{fig:sap_coeff}
\end{figure}

For the SR Select fit, the estimated coefficient functions in Figure~\ref{fig:sap_coeff} show distinct temporal relationships between meteorological conditions and sap flux density. The main effects of radiation, temperature and vapour pressure deficit exhibit positive regions near the diagonal $s=t$, whereas relative humidity displays a predominantly negative diagonal pattern. These associations are particularly apparent during the daytime, when meteorological conditions and sap flux undergo their largest changes. The interaction surfaces further show that the relationship involving radiation varies with the accompanying meteorological trajectories. The interaction between radiation and temperature contains a broad positive region, while the interaction between radiation and vapour pressure deficit exhibits a pronounced negative region for combinations of daytime predictor values. The interaction between radiation and relative humidity changes sign according to the times at which the two predictors are observed, indicating that their fitted joint association with afternoon sap flux depends on the temporal combination of radiation and humidity conditions. 

\subsubsection{Prediction over consecutive missing periods}\label{subsubsec:sap_temporal}

We also examine predictive performance when missing daily sap flow curves occur over consecutive periods, as may arise in practice due to equipment malfunction or interruptions in data collection \citep{WangRenninger2025}. Motivated by the consideration of weekly and monthly gaps in related environmental gap-filling studies \citep{Zhu2022}, we investigate two partitioning schemes at both temporal scales.

In the first scheme, multiple blocks are withheld for testing while retaining a training--test ratio broadly comparable to that of the preceding experiment. The year is divided into 52 calendar blocks beginning on 1 January, with the final block covering 24--31 December. Only the 358 complete days are retained within these blocks. For weekly partitioning, 10 of the 52 blocks are randomly selected for testing in each of 100 partitions, whereas monthly partitioning considers all 66 combinations of two calendar months. No buffer is imposed in this scheme because excluding neighbouring days around multiple test blocks would substantially reduce the available training sample. In the second scheme, individual weekly or monthly blocks are withheld in turn, yielding 52 and 12 partitions, respectively. To reduce the potential influence of temporal dependence between neighbouring daily curves, observations within seven calendar days before and after each individual test block are excluded from training.

All nine method--specification combinations are refitted using the original estimation and tuning procedures, with random cross-validation at the day level within each training set. Since the number of test observations varies across partitions, we compute pooled MSPE and predictive $R^2$ as
\begin{align}
\MSPE_{\mathrm{pool}}
&=\frac{\displaystyle\sum_{r=1}^{R}\sum_{i\in\mathcal{T}_r}\sum_{j=1}^{m}\{Y_i(t_j)-\widehat Y_i^{(r)}(t_j)\}^2}
{\displaystyle m\sum_{r=1}^{R}|\mathcal{T}_r|},\\
R^2_{\mathrm{pred,pool}}
&=1-\frac{\displaystyle\sum_{r=1}^{R}\sum_{i\in\mathcal{T}_r}\sum_{j=1}^{m}\{Y_i(t_j)-\widehat Y_i^{(r)}(t_j)\}^2}
{\displaystyle\sum_{r=1}^{R}\sum_{i\in\mathcal{T}_r}\sum_{j=1}^{m}\{Y_i(t_j)-\overline Y_{\mathrm{tr}}^{(r)}(t_j)\}^2},
\end{align}
where $R$ is the number of partitions, $\mathcal{T}_r$ is the test set of partition $r$, and $\widehat Y_i^{(r)}(t_j)$ and $\overline Y_{\mathrm{tr}}^{(r)}(t_j)$ denote the corresponding predicted response and training sample mean response, respectively.

\begin{table}[!htb]
\centering
\caption{\small Pooled MSPE and predictive $R^2$ under weekly and monthly block partitioning of the sap flow data. Values in parentheses are standard deviations of partition-specific MSPEs, expressed in the same units as MSPE, $(\mathrm{cm}^3\,\mathrm{cm}^{-2}\,\mathrm{h}^{-1})^2$. Individual block holdouts exclude observations within seven calendar days before and after each test block from training. Boldface indicates the lowest pooled MSPE and highest pooled predictive $R^2$ under each scheme.}
\label{tab:sap_temporal}
\small
\setlength{\tabcolsep}{4pt}
\begin{tabular*}{\textwidth}{@{\extracolsep{\fill}}lcccccccc@{}}
\toprule
& \multicolumn{4}{c}{Multiple block holdouts}
& \multicolumn{4}{c}{Individual block holdouts}\\
\cmidrule(lr){2-5}\cmidrule(lr){6-9}
& \multicolumn{2}{c}{Weekly}
& \multicolumn{2}{c}{Monthly}
& \multicolumn{2}{c}{Weekly}
& \multicolumn{2}{c}{Monthly}\\
\cmidrule(lr){2-3}\cmidrule(lr){4-5}
\cmidrule(lr){6-7}\cmidrule(lr){8-9}
Method & $\MSPE_{\mathrm{pool}}$ & $R^2_{\mathrm{pred,pool}}$ & $\MSPE_{\mathrm{pool}}$ & $R^2_{\mathrm{pred,pool}}$ & $\MSPE_{\mathrm{pool}}$ & $R^2_{\mathrm{pred,pool}}$ & $\MSPE_{\mathrm{pool}}$ & $R^2_{\mathrm{pred,pool}}$\\
\midrule
SR Main & 18.36 (5.15) & 0.9374 & 20.47 (11.02) & 0.9336 & 18.97 (17.39) & 0.9365 & 21.62 (18.29) & 0.9318\\
SR All & 16.01 (5.23) & 0.9454 & 17.73 (10.39) & 0.9425 & 16.55 (18.94) & 0.9446 & 18.53 (16.32) & 0.9416\\
SR Select & \textbf{15.10} (5.42) & \textbf{0.9485} & \textbf{16.43} (10.97) & \textbf{0.9467} & \textbf{15.35} (18.76) & \textbf{0.9487} & \textbf{16.88} (15.84) & \textbf{0.9468}\\
\addlinespace[5pt]
SC Main & 22.29 (5.96) & 0.9240 & 24.45 (12.13) & 0.9207 & 22.79 (19.06) & 0.9238 & 25.72 (19.69) & 0.9189\\
SC All & 21.37 (6.55) & 0.9271 & 22.78 (13.59) & 0.9261 & 21.10 (23.60) & 0.9294 & 22.95 (20.13) & 0.9276\\
SC Select & 21.93 (7.28) & 0.9252 & 23.81 (13.48) & 0.9228 & 21.51 (20.45) & 0.9280 & 24.76 (20.97) & 0.9219\\
\addlinespace[5pt]
PLS Main & 21.08 (5.88) & 0.9281 & 23.34 (12.00) & 0.9243 & 20.99 (19.22) & 0.9298 & 24.45 (19.00) & 0.9229\\
PLS All & 22.93 (8.99) & 0.9218 & 25.69 (17.90) & 0.9167 & 23.08 (28.12) & 0.9228 & 27.89 (28.32) & 0.9121\\
PLS Select & 20.86 (6.61) & 0.9288 & 23.21 (14.12) & 0.9247 & 22.56 (27.86) & 0.9245 & 23.70 (22.18) & 0.9253\\
\bottomrule
\end{tabular*}
\end{table}

Table \ref{tab:sap_temporal} shows that SR Select achieves the lowest pooled MSPE and highest pooled predictive $R^2$ under all four partitioning schemes. Compared with random daily partitioning, prediction errors increase for all three selected methods under block partitioning, indicating that random partitioning gives comparatively optimistic results. Nevertheless, SR Select remains the best performing method under all partitioning schemes. Greater variability is observed for individual block holdouts than for multiple block holdouts. Consistent with the preceding experiment, the inclusion of second-order effects and subsequent effect selection improve the aggregate predictive performance of SR. Effect selection for SR Select also remains consistent, with radiation, temperature, vapour pressure deficit and relative humidity retained as main effects in every partition. The interactions between radiation and each of these other three predictors remain the most frequently selected second-order effects.

\FloatBarrier

\section{Discussion and concluding remarks}
\label{sec:discussion}

Second-order function-on-function regression extends linear FoFR models by allowing quadratic and interaction effects, but introduces considerable estimation complexity. SR addresses this through separate basis resolutions for main and second-order effects, together with two-level ridge regularisation. By allowing $L_I< L_M$ as well as equal resolutions, the second-order representation can be less complex than that of the main effects without imposing a uniformly coarse resolution.

Proposition~\ref{prop:fixed_risk} and the simplified orthogonal ridge comparison provide insight into the potential benefit of a reduced second-order space, although the preferred resolution ultimately depends on the underlying regression structure. The simulation studies and real-data applications complement these theoretical results by evaluating the complete procedure with cross-validated tuning and effect selection.

The simulation results reflect this dependence. In setting 1, SC Select achieves the lowest mean MSPE and MSEE among the selected models, whereas SR Select performs best in setting 2. The latter combines localised and oscillatory main effects with comparatively smooth second-order effects, favouring finer main-effect representations. 

The selected basis dimensions provide further evidence of adaptation. Equal and relatively small resolutions are frequently chosen in simulation setting~1, whereas setting~2 generally favours $L_M>L_I$ (Table~\ref{tab:basis_selection}). Similar differences arise in the real-data applications: the Hawaii Ocean data favour the largest value in the main-effect basis grid and relatively large second-order resolutions, whereas the sap flow data generally favour a smaller second-order basis. In both applications, SR Select achieves the lowest mean held-out MSPE among all methods. These findings support allowing the relative basis resolutions to vary across regression problems, rather than prescribing a fixed relationship between them. The restriction $L_I\leq L_M$ provides complexity control, though it can be disadvantageous when second-order effects require finer representations than the main effects.

Overall, SR provides a flexible approach to controlling the complexity of second-order function-on-function regression through basis resolution and coefficient shrinkage. Future work could consider effect-specific or locally adaptive resolutions, as well as more efficient selection procedures for problems involving larger numbers of functional predictors.

\section*{Statements and Declarations}
\subsection*{Funding}
This work was supported by the Universiti Malaya Research Excellence Grant (UMREG 2.0) 2024 [UMREG044-2024]. Zhong Jing Yap was supported by the Universiti Malaya Bright Scholarship. Han~Lin Shang acknowledges the financial support from the Australian Research Council Future Fellowship (FT240100338) and National Natural Science Foundation of China General Program (NSFC72673148).

\subsection*{Competing interests}
The authors declare none.

\subsection*{Author contributions}
All authors contributed to the conception and design of the study. Z.J.Y. developed and implemented the proposed method, conducted the simulations and data analyses, and prepared the first draft of the manuscript. D.P., S.D.-N. and H.L.S. contributed to the methodological development, supervised the research, and reviewed and revised the manuscript. All authors read and approved the final manuscript.

\subsection*{Data and Code availability}
The Hawaii Ocean dataset is available through the \texttt{FRegSigCom} package, and the sap flow data are available through the SAPFLUXNET database \url{https://zenodo.org/records/3971689}. The \Rlogo code used can be accessed at \url{https://github.com/zjyap88/SFoFR.git}.

\newpage
\begin{appendices}

\section{Supporting derivations and identifiability}\label{app:polar_theory}

This appendix establishes the penalised ridge representation and response reconstruction used in Section~\ref{sec:theory}, provides the proof of Proposition~\ref{prop:fixed_risk} and the derivation of the orthogonal ridge comparison in Section~\ref{subsec:interaction_resolution_theory}, and states an identifiability condition for the finite-dimensional regression representation.

\subsection{Penalised minimiser and dual ridge smoother}\label{app:polar_dual}

Let $d=d_M+d_I$ and $\bm{Z}=[\bm{Z}_M\;\bm{Z}_I]\in\mathbb R^{n\times d}$ denote the centred predictor design. Write $
\bm{B}=(\bm{B}_M^\top,\bm{B}_I^\top)^\top
\in\mathbb R^{d\times L_y}
$ and let $\bm{C}\in\mathbb R^{n\times L_y}$ be the centred response-coordinate matrix defined in Appendix~\ref{app:polar_response}. For $\lambda,\rho>0$, put
\begin{equation*}
 \bm{D}_\rho=\operatorname{diag}(\bm{I}_{d_M},\rho\bm{I}_{d_I}),\qquad J(\bm{B})=\frac1n\|\bm{C}-\bm{Z}\bm{B}\|_F^2+\lambda\operatorname{tr}(\bm{B}^\top\bm{D}_\rho\bm{B}).
\end{equation*}
Differentiating gives $\nabla_{\bm{B}}J=2\bm{Z}^\top(\bm{Z}\bm{B}-\bm{C})/n+2\lambda\bm{D}_\rho\bm{B}$, and hence
\begin{equation*}
 (\bm{Z}^\top\bm{Z}+n\lambda\bm{D}_\rho) \widehat{\bm{B}}=\bm{Z}^\top\bm{C}.
\end{equation*}

For any nonzero $\bm{v}=(\bm{v}_M^\top,\bm{v}_I^\top)^\top$, we have
\begin{equation*}
\bm{v}^\top(\bm{Z}^\top\bm{Z}+n\lambda\bm{D}_\rho)\bm{v}
=\|\bm{Z}\bm{v}\|_2^2+n\lambda\bigl(\|\bm{v}_M\|_2^2+\rho\|\bm{v}_I\|_2^2\bigr)>0.
\end{equation*}
Thus the penalised objective is strictly convex and has a unique minimiser, even if $\bm{Z}$ is rank deficient.

Define $\widetilde{\bm{Z}}=\bm{Z}\bm{D}_\rho^{-1/2}=[\bm{Z}_M\;\rho^{-1/2}\bm{Z}_I]$. The primal--dual ridge identity \citep{Hastie2020} gives
\begin{align*}
\bm{Z}\widehat{\bm{B}}&=\widetilde{\bm{Z}}(\widetilde{\bm{Z}}^\top\widetilde{\bm{Z}}+n\lambda\bm{I}_d)^{-1}\widetilde{\bm{Z}}^\top\bm{C}\\
&=\widetilde{\bm{Z}}\widetilde{\bm{Z}}^\top(\widetilde{\bm{Z}}\widetilde{\bm{Z}}^\top+n\lambda\bm{I}_n)^{-1}\bm{C}=\bm{H}\bm{C},
\end{align*}
where $\bm{K}_\rho=\widetilde{\bm{Z}}\widetilde{\bm{Z}}^\top=\bm{Z}_M\bm{Z}_M^\top+\rho^{-1}\bm{Z}_I\bm{Z}_I^\top$ and $\bm{H}=\bm{K}_\rho(\bm{K}_\rho+n\lambda\bm{I}_n)^{-1}$. The middle equality follows from a singular value decomposition of $\widetilde{\bm{Z}}$ and remains valid when it is rank deficient. Since $\bm{H}$ is symmetric and has range contained in $\operatorname{col}(\bm{Z})$, $\bm{P}_Z\bm{H}=\bm{H}\bm{P}_Z=\bm{H}$. Furthermore, $\bm{Z}^\top\bm{1}=0$ implies $\bm{H}\bm{1}=0$, and therefore
\begin{equation}
\bm{P}_n\bm{H}=\bm{H}\bm{P}_n=0.
\label{eq:app_mean_orthogonality}
\end{equation}

\subsection{Predictor preprocessing}
\label{app:predictor_preprocessing}

To place the functional predictors on comparable scales while preserving their relative variation across spline coordinates, each predictor is centred and normalised using a single scale estimated from the training sample. Let $s_1,\ldots,s_{m_s}$ denote the common predictor observation grid and $\overline X_a^{\mathrm{tr}}(s_j)$ the training mean of predictor $a$ at grid point $s_j$, and let $w_j$ be normalised trapezoidal weights satisfying $\sum_{j=1}^{m_s}w_j=1$. The scale is defined by
\begin{equation*}
\kappa_a=\left[\frac{1}{n_{\mathrm{tr}}}\sum_{i=1}^{n_{\mathrm{tr}}}\sum_{j=1}^{m_s}w_j\{X_{ia}(s_j)-\overline X_a^{\mathrm{tr}}(s_j)\}^2\right]^{1/2}.
\end{equation*}
The normalised curves are then given by
\begin{equation*}
\widetilde X_{ia}(s_j)
=\frac{X_{ia}(s_j)-\overline X_a^{\mathrm{tr}}(s_j)}{\kappa_a},
\end{equation*}
where $\kappa_a=1$ is used if the computed scale is numerically degenerate.

The normalised curves are represented using least-squares cubic B-splines, with their coordinates transformed by the square root of the continuous spline Gram matrix. Main-effect coordinates and second-order product columns are subsequently centred using the training sample, without further scaling. All preprocessing quantities are estimated from the training data, and within cross-validation these quantities are re-estimated separately for each training fold.

\subsection{Response-basis extraction and reconstruction}\label{app:polar_response}
Let $\bm{Y}_c=(\bm{I}_n-\bm{P}_n)\bm{Y}$ and let $\bm{B}_y\in\mathbb R^{m\times L_y}$ be the full-column-rank matrix obtained by evaluating the response B-spline basis on the observation grid. Let $\bm{G}_y\in\mathbb R^{L_y\times L_y}$ denote its positive-definite continuous Gram matrix. Under unpenalised, equally weighted least-squares extraction, the response coefficients and their Gram-corrected coordinates are
\begin{equation*}
\bm{A}=\bm{Y}_c\bm{B}_y(\bm{B}_y^\top\bm{B}_y)^{-1},\qquad
\bm{C}=\bm{A}\bm{G}_y^{1/2}.
\end{equation*}
Since the fitted coordinates are $\widehat{\bm{C}}=\bm{H}\bm{C}$, exact Gram reconstruction gives
\begin{align*}
\widehat{\bm{C}}\bm{G}_y^{-1/2}\bm{B}_y^\top
&=\bm{H}\bm{Y}_c\bm{B}_y(\bm{B}_y^\top\bm{B}_y)^{-1}\bm{G}_y^{1/2}\bm{G}_y^{-1/2}\bm{B}_y^\top\\
&=\bm{H}\bm{Y}_c\bm{B}_y(\bm{B}_y^\top\bm{B}_y)^{-1}\bm{B}_y^\top
=\bm{H}\bm{Y}_c\bm{P}_y,
\end{align*}
where $\bm{P}_y=\bm{B}_y(\bm{B}_y^\top\bm{B}_y)^{-1}\bm{B}_y^\top$. This cancellation does not require $\bm{G}_y=\bm{B}_y^\top\bm{B}_y$. Adding the unprojected sample-mean response and using $\bm{H}\bm{P}_n=0$ yields
\begin{equation}
\widehat{\bm{F}}
=\bm{P}_n\bm{Y}+\bm{H}\bm{Y}_c\bm{P}_y
=\bm{P}_n\bm{Y}+\bm{H}\bm{Y}\bm{P}_y.
\label{eq:app_fitted_response}
\end{equation}

\subsection{Proof of Proposition~\ref{prop:fixed_risk}}\label{app:polar_risk_proof}
\begin{proof}
Conditional on $\mathcal X$, the fit-defining matrices are fixed. Write $\bm{Y}=\bm{F}+\bm{\mathcal E}$ and $\bm{F}_c=(\bm{I}_n-\bm{P}_n)\bm{F}$. By \eqref{eq:app_fitted_response} and \eqref{eq:app_mean_orthogonality},
\begin{align*}
\widehat{\bm{F}}-\bm{F}
&=-\bm{F}_c+\bm{H}\bm{F}_c\bm{P}_y+\bm{P}_n\bm{\mathcal E}+\bm{H}\bm{\mathcal E}\bm{P}_y\\
&=-\bm{F}_c(\bm{I}_m-\bm{P}_y)-(\bm{I}_n-\bm{H})\bm{F}_c\bm{P}_y+\bm{P}_n\bm{\mathcal E}+\bm{H}\bm{\mathcal E}\bm{P}_y.
\end{align*}
Since $\bm{I}_n-\bm{H}=(\bm{I}_n-\bm{P}_Z)+(\bm{P}_Z-\bm{H})$, define
\begin{equation*}
\bm{A}_y=\bm{F}_c(\bm{I}_m-\bm{P}_y),\qquad \bm{A}_Z=(\bm{I}_n-\bm{P}_Z)\bm{F}_c\bm{P}_y,\qquad \bm{A}_H=(\bm{P}_Z-\bm{H})\bm{F}_c\bm{P}_y.
\end{equation*}
These three deterministic matrices are mutually orthogonal in the inner product $\langle\bm{A},\bm{B}\rangle_{n,\bm{W}}=n^{-1}\operatorname{tr}(\bm{A}\bm{W}\bm{B}^\top)$, where $\bm{W}=\bm{I}_m/m$. Indeed, $(\bm{I}_m-\bm{P}_y)\bm{P}_y=0$ and the scalar-multiple-of-identity form of $\bm{W}$ give $\langle\bm{A}_y,\bm{A}_Z\rangle_{n,\bm{W}}=\langle\bm{A}_y,\bm{A}_H\rangle_{n,\bm{W}}=0$. Also, $(\bm{I}_n-\bm{P}_Z)(\bm{P}_Z-\bm{H})=0$ by $\bm{P}_Z\bm{H}=\bm{H}$, so $\langle\bm{A}_Z,\bm{A}_H\rangle_{n,\bm{W}}=0$. Consequently,
\begin{equation*}
\|\bm{A}_y+\bm{A}_Z+\bm{A}_H\|_{n,\bm{W}}^2=\|\bm{A}_y\|_{n,\bm{W}}^2+\|\bm{A}_Z\|_{n,\bm{W}}^2+\|\bm{A}_H\|_{n,\bm{W}}^2.
\end{equation*}
The conditional error mean is zero, so the expected cross terms between these deterministic matrices and the random noise terms vanish.

Write $\bm{\varepsilon}_i\in\mathbb R^m$ for the transpose of row $i$ of $\bm{\mathcal E}$. By assumption, $\operatorname{Cov}(\bm{\varepsilon}_i,\bm{\varepsilon}_j\mid\mathcal X)=\bm{\Sigma}$ if $i=j$ and is zero otherwise. Every row of $\bm{P}_n\bm{\mathcal E}$ equals $\overline{\bm{\varepsilon}}^\top$, where $\overline{\bm{\varepsilon}}=n^{-1}\sum_i\bm{\varepsilon}_i$ has conditional covariance $\bm{\Sigma}/n$. Therefore
\begin{equation}
\mathbb E\!\left[\|\bm{P}_n\bm{\mathcal E}\|_{n,\bm{W}}^2\mid\mathcal X\right]
=\operatorname{tr}(\bm{W}\bm{\Sigma}/n)
=\frac{\sigma_W^2}{n}.
\label{eq:app_mean_variance}
\end{equation}
The transpose of row $i$ of $\bm{H}\bm{\mathcal E}\bm{P}_y$ equals $\sum_j H_{ij}\bm{P}_y\bm{\varepsilon}_j$, whose conditional covariance is $\sum_j H_{ij}^2\bm{P}_y\bm{\Sigma}\bm{P}_y$. It follows that
\begin{align}
\mathbb E\!\left[\|\bm{H}\bm{\mathcal E}\bm{P}_y\|_{n,\bm{W}}^2\mid\mathcal X\right]
&=\frac1n\sum_{i,j}H_{ij}^2\operatorname{tr}(\bm{W}\bm{P}_y\bm{\Sigma}\bm{P}_y)\notag\\
&=\frac{\sigma_P^2}{n}\operatorname{tr}(\bm{H}^2),
\label{eq:app_ridge_variance}
\end{align}
using the symmetry of $\bm{H}$. Finally, the cross term between $\bm{P}_n\bm{\mathcal E}$ and $\bm{H}\bm{\mathcal E}\bm{P}_y$ vanishes for every realisation. Indeed, by cyclicity of the trace, $\langle\bm{P}_n\bm{\mathcal E},\bm{H}\bm{\mathcal E}\bm{P}_y\rangle_{n,\bm{W}}=n^{-1}\operatorname{tr}(\bm{H}\bm{P}_n\bm{\mathcal E}\bm{W}\bm{P}_y\bm{\mathcal E}^\top)=0$, since $\bm{H}\bm{P}_n=0$. Combining the three orthogonal squared-bias components with \eqref{eq:app_mean_variance} and \eqref{eq:app_ridge_variance} establishes \eqref{eq:polar_exact_risk}.
\end{proof}

\subsection{Derivation of the orthogonal ridge comparison}\label{app:polar_orthogonal}
Let $\bm{Z}_f=[\bm{Z}_c\;\bm{Z}_e]$ be the orthogonal design in Section~\ref{subsec:interaction_resolution_theory}, where $\bm{Z}_e$ contains $d_e$ additional columns. Since $\bm{Z}_f^\top\bm{Z}_f=n\bm{I}_{d_f}$ and $\bm{Z}_f^\top\bm{1}=0$, the estimated intercept is $\widehat\mu=\overline y=\mu+\overline\varepsilon$ in both fits. Moreover, the estimated coefficients for the shared directions are identical, because they use the same penalties and the design columns are orthogonal. Their contributions to $R_c-R_f$, including that of the intercept, therefore cancel.
\par
For an additional column $\bm{z}_j$ with true coefficient $\theta_j$, the first-order condition for the fine ridge objective gives
\begin{equation*}
\widehat\theta_{f,j}=\frac{\bm{z}_j^\top\bm{y}/n}{1+\lambda\rho}=\omega(\theta_j+\eta_j),\qquad \omega=(1+\lambda\rho)^{-1},\quad \eta_j=\frac{\bm{z}_j^\top\bm{\varepsilon}}{n}.
\end{equation*}
The noise assumptions give $\mathbb E\eta_j=0$ and $\operatorname{Var}(\eta_j)=\sigma^2\|\bm{z}_j\|_2^2/n^2=\sigma^2/n$, since $\|\bm{z}_j\|_2^2/n=1$. Consequently, the fine model's risk contribution is $(1-\omega)^2\theta_j^2+\sigma^2\omega^2/n$, while the coarse model omits the direction and incurs risk $\theta_j^2$. Summing these differences over the additional directions yields
\begin{align*}
R_c-R_f&=\sum_{j=1}^{d_e}\left\{\theta_j^2-(1-\omega)^2\theta_j^2-\frac{\sigma^2\omega^2}{n}\right\}\\
&=(2\omega-\omega^2)\|\bm{\theta}_{\mathrm{omit}}\|_2^2-\frac{\sigma^2\omega^2d_e}{n},
\end{align*}
which is \eqref{eq:orthogonal_comparison}. Since $0<\omega<1$, we have $2\omega-\omega^2>0$, so $R_c<R_f$ if and only if
\begin{equation*}
\|\bm{\theta}_{\mathrm{omit}}\|_2^2<\frac{\sigma^2\omega^2d_e}{n(2\omega-\omega^2)}=\frac{\sigma^2d_e}{n(1+2\lambda\rho)},
\end{equation*}
as stated in \eqref{eq:orthogonal_threshold}.

\subsection{Identifiability of the finite-dimensional representation}\label{app:polar_identifiability}

Let $\bm{z}(X)\in\mathbb R^d$ denote a population feature vector with finite second moments, and consider the row-vector-valued conditional-mean representation $\bm{f}(X)=\bm{\alpha}+\bm{z}(X)^\top\bm{B}$, where $\bm{\alpha}\in\mathbb R^{1\times m}$ is a free intercept and $\bm{B}\in\mathbb R^{d\times m}$. Put $\bm{\Gamma}_z=\operatorname{Cov}\{\bm{z}(X)\}$. The pair $(\bm{\alpha},\bm{B})$ is identifiable from $\bm{f}(X)$ up to almost-sure equality if and only if $\bm{\Gamma}_z$ is positive definite.

To verify sufficiency, suppose $\bm{\alpha}_1+\bm{z}(X)^\top\bm{B}_1=\bm{\alpha}_2+\bm{z}(X)^\top\bm{B}_2$ almost surely and set $\bm{\Delta}=\bm{B}_1-\bm{B}_2$. Subtracting expectations yields $(\bm{z}(X)-\mathbb E\bm{z}(X))^\top\bm{\Delta}=0$ almost surely, from which
\begin{equation*}
0=\mathbb E\!\left[\|(\bm{z}(X)-\mathbb E\bm{z}(X))^\top\bm{\Delta}\|_2^2\right]
=\operatorname{tr}(\bm{\Delta}^\top\bm{\Gamma}_z\bm{\Delta}).
\end{equation*}
If $\bm{\Gamma}_z\succ0$, the last expression vanishes only if $\bm{\Delta}=0$; equality of the means then implies $\bm{\alpha}_1=\bm{\alpha}_2$. Conversely, if $\bm{\Gamma}_z$ is singular, there exists $\bm{v}\ne0$ with $\bm{v}^\top\bm{\Gamma}_z\bm{v}=0$, so $\bm{v}^\top(\bm{z}(X)-\mathbb E\bm{z}(X))=0$ almost surely. For any nonzero $\bm{c}\in\mathbb R^m$, the coefficient matrix $\bm{B}_2=\bm{B}_1+\bm{v}\bm{c}^\top\ne\bm{B}_1$ and intercept $\bm{\alpha}_2=\bm{\alpha}_1-(\mathbb E\bm{z}(X))^\top\bm{v}\bm{c}^\top$ then produce the same conditional mean. Thus positive definiteness is also necessary. When $\bm{z}(X)$ includes squared predictor coordinates, finite second moments of these features require finite fourth moments of the corresponding predictor coordinates.

In the full ordered quadratic representation, the coordinates $u_ju_k$ and $u_ku_j$ coincide for $j\ne k$, so the associated feature covariance is necessarily singular. The identifiability condition therefore applies to a nonredundant representation or an appropriately constrained parameterisation. Removing duplicate coordinates without adjusting their penalty weights can change the ridge estimator. By contrast, the strictly positive ridge penalties in Appendix~\ref{app:polar_dual} ensure uniqueness of the penalised minimiser even with redundant columns. Since the duplicated quadratic coordinates receive equal penalties, their estimated coefficients coincide, yielding a symmetric estimated quadratic coefficient surface $\widehat\gamma_{aa}(u,v,t)$. Furthermore, the columns of $\bm{D}_\rho^{1/2}\widehat{\bm{B}}$ belong to the row space of $\widetilde{\bm{Z}}$, so $\widehat{\bm{B}}$ minimises $\operatorname{tr}(\bm{B}^{\top}\bm{D}_\rho\bm{B})$ among coefficient matrices yielding the same fitted values.


\section{Implementation of stepwise model selection}
\label{app:stepwise}

For a fixed basis architecture $h=(L_M,L_I,L_y)$ and an admissible effect support $\mathcal A=(S_M,S_I)$, the ridge penalties and selected effects are determined by five-fold cross-validation. Let $\mathcal V_k$ denote validation fold $k$ and let $t_1,\ldots,t_m$ be the response observation grid. The cross-validation criterion is
\begin{equation}
\operatorname{CV}_5(\mathcal A;h,\lambda,\rho)
=\frac{1}{5}\sum_{k=1}^{5}\frac{1}{|\mathcal V_k|m}
\sum_{i\in\mathcal V_k}\sum_{j=1}^{m}
\{Y_i(t_j)-\widehat Y_i^{(-k)}(t_j;\mathcal A,h,\lambda,\rho)\}^{2},
\label{eq:stepwise_cv}
\end{equation}
where $\widehat Y_i^{(-k)}$ is obtained by fitting the model without fold $k$. All preprocessing and estimation are performed within the corresponding training folds, and the same folds are used across candidate models.

For a given support, the fully tuned CV score is
\begin{equation}
Q_h(\mathcal A)=\min_{\lambda\in\Lambda,\ \rho\in\mathcal R(\mathcal A)}\operatorname{CV}_5(\mathcal A;h,\lambda,\rho),
\label{eq:stepwise_support_cv}
\end{equation}
where $\Lambda$ and $\mathcal R$ are the penalty grids, with $\mathcal R(\mathcal A)=\mathcal R$ when $S_I\neq\varnothing$ and $\mathcal R(\mathcal A)=\{1\}$ otherwise.

The search begins with the full support $\mathcal A_{\mathrm{full}}=(\{1,\ldots,p\},\{(a,b):1\leq a\leq b\leq p\})$. Let $\mathcal N_H(\mathcal A)$ denote the candidate supports obtained by adding or removing one effect subject to strong heredity. Candidates are screened at the current $\lambda$ and $\rho$, except that $\rho=1$ is used when a candidate has no second-order effects or when second-order effects are first introduced from a main-effects-only model. Only the best screened candidate is fully retuned. Algorithm~\ref{alg:stepwise} summarises the procedure.

\begin{algorithm}[htbp]
\caption{Stepwise effect selection and architecture tuning}
\label{alg:stepwise}
\begin{algorithmic}[1]
\Require Training data, architectures $\mathcal H$, penalty grids $\Lambda,\mathcal R$, tolerance $\tau=10^{-6}$, numerical safeguard $c_{\mathrm{num}}>0$
\For{each $h\in\mathcal H$}
    \State $\mathcal A\gets\mathcal A_{\mathrm{full}}$
    \State Tune $(\widehat\lambda,\widehat\rho)$ for $\mathcal A$ and set $Q\gets Q_h(\mathcal A)$
    \For{$\nu=1,\ldots,60$}
        \State Construct $\mathcal N_H(\mathcal A)$
        \If{$\mathcal N_H(\mathcal A)=\varnothing$}
            \State \textbf{break}
        \EndIf
        \State Screen all $\mathcal A'\in\mathcal N_H(\mathcal A)$ using the current penalties
        \State Let $\mathcal A^*$ be the candidate with the smallest screened CV error
        \State Retune $(\lambda^*,\rho^*)$ for $\mathcal A^*$ and set $Q^*\gets Q_h(\mathcal A^*)$
        \If{$(Q-Q^*)/\max\{|Q|,c_{\mathrm{num}}\}>\tau$}
            \State $(\mathcal A,\widehat\lambda,\widehat\rho,Q)\gets(\mathcal A^*,\lambda^*,\rho^*,Q^*)$
        \Else
            \State \textbf{break}
        \EndIf
    \EndFor
    \State Store $(\widehat{\mathcal A}_h,\widehat\lambda_h,\widehat\rho_h,\widehat Q_h)\gets(\mathcal A,\widehat\lambda,\widehat\rho,Q)$
\EndFor
\State $\widehat h\gets\arg\min_{h\in\mathcal H}\widehat Q_h$
\State Refit the selected model using all training observations
\State \Return $\widehat h,\widehat{\mathcal A}_{\widehat h}$, selected penalties and fitted model
\end{algorithmic}
\end{algorithm}

\FloatBarrier

\section{Effect-selection results}\label{app:selection_results}

Tables~\ref{tab:selection_sim1}--\ref{tab:selection_sap} report the selection results for the original 100 replications or random partitions. SR, SC and PLS refer to their Select specifications. The indices $a$ and $(ab)$ denote the main effect of predictor $a$ and the second-order effect involving predictors $a$ and $b$, respectively. Underlined indices identify the true active effects in the simulations.
\setcounter{table}{0}
\renewcommand{\thetable}{\thesection.\arabic{table}}
\renewcommand{\theHtable}{\thesection.\arabic{table}}
\begin{table}[!htbp]
\centering
\caption{\small Effect-selection counts over 100 replications per lag in simulation setting~1.}
\label{tab:selection_sim1}
\small
\setlength{\tabcolsep}{5pt}
\begin{tabular*}{\linewidth}{@{\extracolsep{\fill}}llrrrrrrrrrr@{}}
\toprule
 &  & \multicolumn{5}{c}{Main effects} & \multicolumn{5}{c}{Quadratic effects} \\
\cmidrule(lr){3-7}\cmidrule(lr){8-12}
Lag & Method & $1$ & \underline{$2$} & \underline{$3$} & \underline{$4$} & \underline{$5$} & $(11)$ & \underline{$(22)$} & $(33)$ & $(44)$ & $(55)$ \\
\midrule
2 & SR & 75 & 98 & 100 & 100 & 100 & 20 & 67 & 43 & 70 & 62 \\
 & SC & 51 & 94 & 99 & 96 & 98 & 12 & 56 & 21 & 30 & 30 \\
 & PLS & 96 & 95 & 100 & 97 & 99 & 53 & 40 & 23 & 29 & 58 \\
\addlinespace[2pt]
4 & SR & 77 & 100 & 99 & 100 & 100 & 18 & 51 & 47 & 71 & 61 \\
 & SC & 49 & 92 & 98 & 98 & 99 & 12 & 33 & 29 & 43 & 31 \\
 & PLS & 81 & 94 & 98 & 92 & 100 & 38 & 37 & 23 & 33 & 58 \\
\bottomrule
\end{tabular*}
\par\medskip
\begin{tabular*}{\linewidth}{@{\extracolsep{\fill}}llrrrrrrrrrr@{}}
\toprule
 &  & \multicolumn{10}{c}{Interaction effects} \\
\cmidrule(lr){3-12}
Lag & Method & $(12)$ & $(13)$ & $(14)$ & $(15)$ & $(23)$ & $(24)$ & $(25)$ & \underline{$(34)$} & $(35)$ & \underline{$(45)$} \\
\midrule
2 & SR & 33 & 22 & 18 & 24 & 37 & 36 & 25 & 75 & 62 & 89 \\
 & SC & 14 & 6 & 5 & 7 & 15 & 12 & 13 & 28 & 21 & 75 \\
 & PLS & 79 & 73 & 75 & 86 & 71 & 59 & 67 & 92 & 80 & 94 \\
\addlinespace[2pt]
4 & SR & 22 & 17 & 29 & 21 & 44 & 44 & 36 & 70 & 54 & 82 \\
 & SC & 13 & 10 & 2 & 3 & 27 & 18 & 14 & 30 & 20 & 61 \\
 & PLS & 60 & 50 & 43 & 62 & 65 & 51 & 60 & 77 & 70 & 85 \\
\bottomrule
\end{tabular*}
\end{table}

\begin{table}[!htbp]
\centering
\caption{\small Effect-selection counts over 100 replications per lag in simulation setting~2.}
\label{tab:selection_sim2}
\small
\setlength{\tabcolsep}{11pt}
\begin{tabular*}{\linewidth}{@{\extracolsep{\fill}}llrrrrrrrrrr@{}}
\toprule
 &  & \multicolumn{5}{c}{Main effects} & \multicolumn{5}{c}{Quadratic effects} \\
\cmidrule(lr){3-7}\cmidrule(lr){8-12}
Lag & Method & \underline{$1$} & \underline{$2$} & \underline{$3$} & \underline{$4$} & $5$ & \underline{$(11)$} & $(22)$ & $(33)$ & $(44)$ & $(55)$ \\
\midrule
2 & SR & 100 & 100 & 100 & 100 & 82 & 92 & 49 & 55 & 38 & 11 \\
 & SC & 88 & 86 & 61 & 99 & 26 & 25 & 16 & 10 & 7 & 0 \\
 & PLS & 100 & 97 & 89 & 100 & 97 & 61 & 22 & 17 & 18 & 31 \\
\addlinespace[2pt]
4 & SR & 100 & 100 & 100 & 100 & 87 & 84 & 61 & 55 & 42 & 22 \\
 & SC & 87 & 81 & 81 & 96 & 40 & 21 & 8 & 20 & 11 & 2 \\
 & PLS & 100 & 98 & 76 & 100 & 96 & 33 & 13 & 5 & 8 & 24 \\
\bottomrule
\end{tabular*}
\par\medskip
\begin{tabular*}{\linewidth}{@{\extracolsep{\fill}}llrrrrrrrrrr@{}}
\toprule
 &  & \multicolumn{10}{c}{Interaction effects} \\
\cmidrule(lr){3-12}
Lag & Method & $(12)$ & $(13)$ & $(14)$ & $(15)$ & \underline{$(23)$} & $(24)$ & $(25)$ & \underline{$(34)$} & $(35)$ & $(45)$ \\
\midrule
2 & SR & 43 & 33 & 23 & 18 & 76 & 37 & 23 & 78 & 36 & 19 \\
 & SC & 8 & 5 & 1 & 0 & 21 & 6 & 1 & 15 & 2 & 1 \\
 & PLS & 78 & 54 & 69 & 83 & 72 & 54 & 76 & 69 & 58 & 77 \\
\addlinespace[2pt]
4 & SR & 56 & 45 & 29 & 19 & 70 & 38 & 29 & 76 & 30 & 25 \\
 & SC & 13 & 8 & 4 & 2 & 28 & 7 & 1 & 8 & 3 & 2 \\
 & PLS & 79 & 39 & 53 & 74 & 49 & 47 & 49 & 49 & 30 & 71 \\
\bottomrule
\end{tabular*}
\end{table}

\begin{table}[!htbp]
\centering
\caption{\small True-positive rates (TPR) and false-positive rates (FPR), expressed as percentages, and mean model sizes over 100 replications per setting and lag. Both settings contain four active main effects and three active second-order effects among 20 candidate effects.}
\label{tab:selection_summary}
\small
\setlength{\tabcolsep}{19pt}
\begin{tabular}{@{}lllrrrrr@{}}
\toprule
& & & \multicolumn{2}{c}{Main effects} & \multicolumn{2}{c}{Second-order effects} & \\
\cmidrule(lr){4-5}\cmidrule(lr){6-7}
Setting & Lag & Method & TPR & FPR & TPR & FPR & Mean size \\
\midrule
1 & 2 & SR & 99.50 & 75.00 & 77.00 & 37.67 & 11.56 \\
 &  & SC & 96.75 & 51.00 & 53.00 & 15.50 & 7.83 \\
 &  & PLS & 97.75 & 96.00 & 75.33 & 62.75 & 14.66 \\
\addlinespace[2pt]
 & 4 & SR & 99.75 & 77.00 & 67.67 & 38.67 & 11.43 \\
 &  & SC & 96.75 & 49.00 & 41.33 & 18.50 & 7.82 \\
 &  & PLS & 96.00 & 81.00 & 66.33 & 51.08 & 12.77 \\
\addlinespace[2pt]
2 & 2 & SR & 100.00 & 82.00 & 82.00 & 32.08 & 11.13 \\
 &  & SC & 83.50 & 26.00 & 20.33 & 4.75 & 4.78 \\
 &  & PLS & 96.50 & 97.00 & 67.33 & 53.08 & 13.22 \\
\addlinespace[2pt]
 & 4 & SR & 100.00 & 87.00 & 76.67 & 37.58 & 11.68 \\
 &  & SC & 86.25 & 40.00 & 19.00 & 6.75 & 5.23 \\
 &  & PLS & 93.50 & 96.00 & 43.67 & 41.00 & 10.93 \\
\bottomrule
\end{tabular}
\end{table}
\begin{table}[!htbp]
\centering
\caption{\small Effect-selection counts over the 100 Hawaii Ocean partitions. Predictors 1--4 denote potential density, temperature, oxygen and chloropigment, respectively. Mean size is the mean number of selected effects.}
\label{tab:selection_ocean}
\small
\setlength{\tabcolsep}{20pt}
\begin{tabular*}{\linewidth}{@{\extracolsep{\fill}}lrrrrrrrr@{}}
\toprule
 & \multicolumn{4}{c}{Main effects} & \multicolumn{4}{c}{Quadratic effects} \\
\cmidrule(lr){2-5}\cmidrule(lr){6-9}
Method & $1$ & $2$ & $3$ & $4$ & $(11)$ & $(22)$ & $(33)$ & $(44)$ \\
\midrule
SR & 100 & 100 & 0 & 0 & 0 & 100 & 0 & 0 \\
SC & 100 & 100 & 0 & 8 & 99 & 100 & 0 & 2 \\
PLS & 100 & 100 & 0 & 0 & 100 & 4 & 0 & 0 \\
\bottomrule
\end{tabular*}
\par\medskip
\begin{tabular*}{\linewidth}{@{\extracolsep{\fill}}lrrrrrrr@{}}
\toprule
 & \multicolumn{6}{c}{Interaction effects} &  \\
\cmidrule(lr){2-7}
Method & $(12)$ & $(13)$ & $(14)$ & $(23)$ & $(24)$ & $(34)$ & Mean size \\
\midrule
SR & 0 & 0 & 0 & 0 & 0 & 0 & 3.00 \\
SC & 98 & 0 & 0 & 0 & 0 & 0 & 5.07 \\
PLS & 97 & 0 & 0 & 0 & 0 & 0 & 4.01 \\
\bottomrule
\end{tabular*}
\end{table}

\begin{table}[!htbp]
\centering
\caption{\small Effect-selection counts over the 100 random sap flow partitions. Predictors 1--5 denote radiation, air temperature, vapour pressure deficit, wind speed and relative humidity, respectively. Mean size is the mean number of selected effects.}
\label{tab:selection_sap}
\small
\setlength{\tabcolsep}{10pt}
\begin{tabular*}{\linewidth}{@{\extracolsep{\fill}}lrrrrrrrrrr@{}}
\toprule
 & \multicolumn{5}{c}{Main effects} & \multicolumn{5}{c}{Quadratic effects} \\
\cmidrule(lr){2-6}\cmidrule(lr){7-11}
Method & $1$ & $2$ & $3$ & $4$ & $5$ & $(11)$ & $(22)$ & $(33)$ & $(44)$ & $(55)$ \\
\midrule
SR & 100 & 100 & 100 & 7 & 100 & 27 & 8 & 5 & 2 & 7 \\
SC & 100 & 100 & 100 & 12 & 100 & 0 & 25 & 52 & 0 & 0 \\
PLS & 100 & 100 & 100 & 0 & 100 & 6 & 18 & 0 & 0 & 41 \\
\bottomrule
\end{tabular*}
\par\medskip
\begin{tabular*}{\linewidth}{@{\extracolsep{\fill}}lrrrrrrrrrrr@{}}
\toprule
 & \multicolumn{10}{c}{Interaction effects} &  \\
\cmidrule(lr){2-11}
Method & $(12)$ & $(13)$ & $(14)$ & $(15)$ & $(23)$ & $(24)$ & $(25)$ & $(34)$ & $(35)$ & $(45)$ & Mean size \\
\midrule
SR & 100 & 99 & 6 & 92 & 32 & 1 & 32 & 1 & 17 & 1 & 8.37 \\
SC & 0 & 0 & 0 & 0 & 44 & 0 & 3 & 2 & 26 & 0 & 5.64 \\
PLS & 77 & 2 & 0 & 16 & 5 & 0 & 15 & 0 & 76 & 0 & 6.56 \\
\bottomrule
\end{tabular*}
\end{table}

\FloatBarrier
\section{Basis-resolution selection}\label{app:basis_results}
Tables~\ref{tab:sr_basis_sim}--\ref{tab:pls_basis_app} summarise the selected basis dimensions over the original 100 replications per setting and lag or 100 random partitions per application. SC is omitted because its basis dimensions are fixed. For SR Main, the second-order basis dimension is not applicable.
\setcounter{table}{0}
\renewcommand{\thetable}{\thesection.\arabic{table}}
\renewcommand{\theHtable}{\thesection.\arabic{table}}
\begin{table}[!htbp]
\centering
\caption{\small SR basis-resolution selection in the simulations. Counts are out of 100 replications per setting and lag. Modal architectures are $(L_M,L_I,L_y)$, or $(L_M,L_y)$ for Main. The last column counts selections with $L_M>L_I$.}
\label{tab:sr_basis_sim}
\small
\setlength{\tabcolsep}{5pt}
\begin{tabular}{@{\extracolsep{\fill}}lllrrrrrrrrlr@{}}
\toprule
 &  &  & \multicolumn{5}{c}{Selected $L_M$} & \multicolumn{3}{c}{Mean} &  &  \\
\cmidrule(lr){4-8}\cmidrule(lr){9-11}
Setting & Lag & Specification & 4 & 6 & 8 & 10 & 15 & $L_M$ & $L_I$ & $L_y$ & Modal architecture (count) & $L_M>L_I$ \\
\midrule
1 & 2 & Main & 81 & 11 & 4 & 2 & 2 & 4.72 & -- & 4.60 & $(4,4)$ (67) & -- \\
 &  & All & 76 & 14 & 7 & 1 & 2 & 4.84 & 4.12 & 4.10 & $(4,4,4)$ (72) & 19 \\
 &  & Select & 72 & 14 & 10 & 2 & 2 & 5.02 & 4.16 & 4.14 & $(4,4,4)$ (66) & 23 \\
 &  & True & 71 & 18 & 3 & 6 & 2 & 5.06 & 4.10 & 4.16 & $(4,4,4)$ (67) & 25 \\
\addlinespace[2pt]
 & 4 & Main & 74 & 13 & 3 & 5 & 5 & 5.23 & -- & 4.34 & $(4,4)$ (60) & -- \\
 &  & All & 76 & 13 & 7 & 3 & 1 & 4.83 & 4.18 & 4.22 & $(4,4,4)$ (65) & 20 \\
 &  & Select & 71 & 18 & 5 & 4 & 2 & 5.02 & 4.28 & 4.30 & $(4,4,4)$ (60) & 21 \\
 &  & True & 71 & 18 & 7 & 1 & 3 & 5.03 & 4.16 & 4.16 & $(4,4,4)$ (64) & 26 \\
\midrule
2 & 2 & Main & 0 & 44 & 35 & 16 & 5 & 7.79 & -- & 6.44 & $(6,6)$ (39) & -- \\
 &  & All & 0 & 39 & 45 & 14 & 2 & 7.64 & 4.14 & 5.86 & $(8,4,6)$ (38) & 96 \\
 &  & Select & 0 & 34 & 45 & 18 & 3 & 7.89 & 4.30 & 5.80 & $(8,4,6)$ (36) & 92 \\
 &  & True & 0 & 45 & 38 & 15 & 2 & 7.54 & 4.14 & 5.86 & $(6,4,6)$ (39) & 97 \\
\addlinespace[2pt]
 & 4 & Main & 0 & 40 & 38 & 17 & 5 & 7.89 & -- & 6.38 & $(6,6)$ (32) & -- \\
 &  & All & 0 & 29 & 45 & 19 & 7 & 8.29 & 4.18 & 5.96 & $(8,4,6)$ (37) & 97 \\
 &  & Select & 0 & 34 & 42 & 15 & 9 & 8.25 & 4.36 & 5.80 & $(8,4,6)$ (32) & 95 \\
 &  & True & 0 & 29 & 44 & 20 & 7 & 8.31 & 4.20 & 5.92 & $(8,4,6)$ (37) & 97 \\
\bottomrule
\end{tabular}
\end{table}
\begin{table}[!htbp]
\centering
\caption{\small PLS basis-resolution selection in the simulations. Counts are out of 100 replications per setting and lag. Modal architectures are $(L_x,L_y)$.}
\label{tab:pls_basis_sim}
\small
\setlength{\tabcolsep}{9pt}
\begin{tabular}{@{\extracolsep{\fill}}lllrrrrrrrl@{}}
\toprule
 &  &  & \multicolumn{5}{c}{Selected $L_x$} & \multicolumn{2}{c}{Mean} &  \\
\cmidrule(lr){4-8}\cmidrule(lr){9-10}
Setting & Lag & Specification & 4 & 6 & 8 & 10 & 15 & $L_x$ & $L_y$ & Modal architecture (count) \\
\midrule
1 & 2 & Main & 69 & 15 & 8 & 5 & 3 & 5.25 & 6.35 & $(4,4)$ (35) \\
 &  & All & 94 & 5 & 1 & 0 & 0 & 4.14 & 5.98 & $(4,4)$ (50) \\
 &  & Select & 95 & 4 & 1 & 0 & 0 & 4.12 & 7.93 & $(4,6)$ (28) \\
 &  & True & 98 & 2 & 0 & 0 & 0 & 4.04 & 5.46 & $(4,4)$ (52) \\
\addlinespace[2pt]
 & 4 & Main & 74 & 15 & 4 & 3 & 4 & 5.08 & 6.78 & $(4,6)$ (25) \\
 &  & All & 97 & 3 & 0 & 0 & 0 & 4.06 & 6.07 & $(4,4)$ (50) \\
 &  & Select & 99 & 1 & 0 & 0 & 0 & 4.02 & 7.35 & $(4,6)$ (33) \\
 &  & True & 97 & 3 & 0 & 0 & 0 & 4.06 & 5.97 & $(4,4)$ (42) \\
\midrule
2 & 2 & Main & 0 & 49 & 32 & 5 & 14 & 8.10 & 8.51 & $(6,6)$ (17) \\
 &  & All & 45 & 39 & 9 & 5 & 2 & 5.66 & 6.56 & $(4,4)$ (21) \\
 &  & Select & 22 & 62 & 12 & 4 & 0 & 5.96 & 8.04 & $(6,4)$ (16) \\
 &  & True & 11 & 83 & 6 & 0 & 0 & 5.90 & 8.20 & $(6,6)$ (25) \\
\addlinespace[2pt]
 & 4 & Main & 0 & 36 & 31 & 22 & 11 & 8.49 & 8.18 & $(6,6)$ (14) \\
 &  & All & 31 & 57 & 6 & 4 & 2 & 5.84 & 6.62 & $(6,4)$ (24) \\
 &  & Select & 7 & 80 & 9 & 4 & 0 & 6.20 & 8.07 & $(6,6)$ (27) \\
 &  & True & 3 & 91 & 4 & 2 & 0 & 6.10 & 7.63 & $(6,6)$ (36) \\
\bottomrule
\end{tabular}
\end{table}
\begin{table}[!htbp]
\centering
\caption{\small SR basis-resolution selection in the real-data applications. Counts are out of 100 partitions per application. Modal architectures are $(L_M,L_I,L_y)$, or $(L_M,L_y)$ for Main. The last column counts selections with $L_M>L_I$.}
\label{tab:sr_basis_app}
\small
\setlength{\tabcolsep}{5pt}
\begin{tabular}{@{\extracolsep{\fill}}llrrrrrrrlr@{}}
\toprule
 &  & \multicolumn{4}{c}{Selected $L_M$} & \multicolumn{3}{c}{Mean} &  &  \\
\cmidrule(lr){3-6}\cmidrule(lr){7-9}
Dataset & Specification & 6 & 10 & 15 & 20 & $L_M$ & $L_I$ & $L_y$ & Modal architecture (count) & $L_M>L_I$ \\
\midrule
Hawaii Ocean & Main & 0 & 100 & 0 & 0 & 10.00 & -- & 10.00 & $(10,10)$ (100) & -- \\
 & All & 0 & 100 & 0 & 0 & 10.00 & 5.10 & 10.00 & $(10,4,10)$ (63) & 94 \\
 & Select & 0 & 0 & 4 & 96 & 19.80 & 17.78 & 19.80 & $(20,18,20)$ (49) & 70 \\
\midrule
Sap flow & Main & 0 & 0 & 3 & 97 & 19.85 & -- & 20.00 & $(20,20)$ (97) & -- \\
 & All & 0 & 0 & 4 & 96 & 19.80 & 11.62 & 19.95 & $(20,10,20)$ (45) & 99 \\
 & Select & 0 & 0 & 7 & 93 & 19.65 & 8.66 & 19.80 & $(20,8,20)$ (43) & 99 \\
\bottomrule
\end{tabular}
\end{table}
\begin{table}[!htbp]
\centering
\caption{\small PLS basis-resolution selection in the real-data applications. Counts are out of 100 partitions per application. Modal architectures are $(L_x,L_y)$.}
\label{tab:pls_basis_app}
\small
\setlength{\tabcolsep}{10pt}
\begin{tabular}{@{\extracolsep{\fill}}llrrrrrrl@{}}
\toprule
 &  & \multicolumn{4}{c}{Selected $L_x$} & \multicolumn{2}{c}{Mean} &  \\
\cmidrule(lr){3-6}\cmidrule(lr){7-8}
Dataset & Specification & 6 & 10 & 15 & 20 & $L_x$ & $L_y$ & Modal architecture (count) \\
\midrule
Hawaii Ocean & Main & 2 & 97 & 1 & 0 & 9.97 & 7.28 & $(10,6)$ (65) \\
 & All & 99 & 1 & 0 & 0 & 6.04 & 6.00 & $(6,6)$ (99) \\
 & Select & 0 & 8 & 92 & 0 & 14.60 & 14.85 & $(15,15)$ (87) \\
\midrule
Sap flow & Main & 2 & 60 & 36 & 2 & 11.92 & 18.95 & $(10,20)$ (46) \\
 & All & 5 & 24 & 8 & 63 & 16.50 & 17.90 & $(20,20)$ (45) \\
 & Select & 16 & 39 & 36 & 9 & 12.06 & 17.20 & $(10,15)$ (26) \\
\bottomrule
\end{tabular}
\end{table}
\FloatBarrier
\end{appendices}

\newpage
\bibliographystyle{plainnat}
\bibliography{sn-bibliography}

@article{Matsui2020,
    author  = {Matsui, Hidetoshi},
    title   = {Quadratic regression for functional response models},
    journal = {Econometrics and Statistics},
    volume  = {13},
    pages   = {125--136},
    year    = {2020},
    doi     = {10.1016/j.ecosta.2018.12.003}
}

@article{vandeWiel2016,
    author  = {van de Wiel, Mark A. and Lien, Tonje G. and Verlaat, Wina and van Wieringen, Wessel N. and Wilting, Saskia M.},
    title   = {Better prediction by use of co-data: adaptive group-regularized ridge regression},
    journal = {Statistics in Medicine},
    volume  = {35},
    number  = {3},
    pages   = {368--381},
    year    = {2016},
    doi     = {10.1002/sim.6732}
}

@article{BeyaztasShang2021,
    author  = {Beyaztas, Ufuk and Shang, Han Lin},
    title   = {A partial least squares approach for function-on-function interaction regression},
    journal = {Computational Statistics},
    volume  = {36},
    number  = {2},
    pages   = {911--939},
    year    = {2021},
    doi     = {10.1007/s00180-020-01058-z}
}

@article{JinSunDu2023,
    author  = {Jin, Honghe and Sun, Xiaoxiao and Du, Pang},
    title   = {Optimal function-on-function regression with interaction between functional predictors},
    journal = {Statistica Sinica},
    volume  = {33},
    number  = {2},
    pages   = {1047--1068},
    year    = {2023},
    doi     = {10.5705/ss.202021.0079}
}

@article{KarlLukas1996,
    author  = {Karl, David M. and Lukas, Roger},
    title   = {The {Hawaii} {Ocean} {Time-series} ({HOT}) program: Background, rationale and field implementation},
    journal = {Deep Sea Research Part II: Topical Studies in Oceanography},
    volume  = {43},
    number  = {2},
    pages   = {129--156},
    year    = {1996},
    doi     = {10.1016/0967-0645(96)00005-7}
}

@article{LuoQi2019,
    author  = {Luo, Ruiyan and Qi, Xin},
    title   = {Interaction Model and Model Selection for Function-on-Function Regression},
    journal = {Journal of Computational and Graphical Statistics},
    volume  = {28},
    number  = {2},
    pages   = {309--322},
    year    = {2019},
    doi     = {10.1080/10618600.2018.1514310}
}

@article{Poyatos2021,
    author  = {Poyatos, R. and Granda, V. and Flo, V. and Adams, M. A. and Adorján, B. and Aguadé, D. and others},
    title   = {Global transpiration data from sap flow measurements: the {SAPFLUXNET} database},
    journal = {Earth System Science Data},
    volume  = {13},
    number  = {6},
    pages   = {2607--2649},
    year    = {2021},
    doi     = {10.5194/essd-13-2607-2021}
}

@article{SunWang2020,
    author  = {Sun, Yifan and Wang, Qihua},
    title   = {Function-on-function quadratic regression models},
    journal = {Computational Statistics \& Data Analysis},
    volume  = {142},
    pages   = {106814},
    year    = {2020},
    doi     = {10.1016/j.csda.2019.106814}
}

@article{IvanescuEtAl2015,
    author  = {Ivanescu, Andrada E. and Staicu, Ana-Maria and Scheipl, Fabian and Greven, Sonja},
    title   = {Penalized function-on-function regression},
    journal = {Computational Statistics},
    volume  = {30},
    number  = {2},
    pages   = {539--568},
    year    = {2015},
    doi     = {10.1007/s00180-014-0548-4}
}

@article{LuoQi2017,
    author  = {Luo, Ruiyan and Qi, Xin},
    title   = {Function-on-Function Linear Regression by Signal Compression},
    journal = {Journal of the American Statistical Association},
    volume  = {112},
    number  = {518},
    pages   = {690--705},
    year    = {2017},
    doi     = {10.1080/01621459.2016.1164053}
}

@article{KimEtAl2018,
    author  = {Kim, Janet S. and Staicu, Ana-Maria and Maity, Arnab and Carroll, Raymond J. and Ruppert, David},
    title   = {Additive Function-on-Function Regression},
    journal = {Journal of Computational and Graphical Statistics},
    volume  = {27},
    number  = {1},
    pages   = {234--244},
    year    = {2018},
    doi     = {10.1080/10618600.2017.1356730}
}

@book{Schumaker2007,
    author    = {Schumaker, Larry},
    title     = {Spline Functions: Basic Theory},
    series    = {Cambridge Mathematical Library},
    edition   = {3rd},
    publisher = {Cambridge University Press},
    address   = {Cambridge},
    year      = {2007},
    doi       = {10.1017/CBO9780511618994}
}

@article{ROQUET201529,
    author = {Roquet, Fabien and Madec, Gurvan and McDougall, Trevor J. and Barker, Paul M.},
    title   = {Accurate polynomial expressions for the density and specific volume of seawater using the {TEOS-10} standard},
    journal = {Ocean Modelling},
    volume  = {90},
    pages   = {29--43},
    year    = {2015},
    doi     = {10.1016/j.ocemod.2015.04.002}
}

@article{BIEN2013,
    author  = {Bien, Jacob and Taylor, Jonathan and Tibshirani, Robert},
    title   = {A lasso for hierarchical interactions},
    journal = {The Annals of Statistics},
    volume  = {41},
    number  = {3},
    pages   = {1111--1141},
    year    = {2013},
    doi     = {10.1214/13-AOS1096}
}

@manual{FRegSigCom,
    author = {Luo, Ruiyan and Qi, Xin},
    title  = {{FRegSigCom}: Functional Regression using Signal Compression Approach},
    year   = {2018},
    note   = {R package version 0.3.0},
    url    = {https://CRAN.R-project.org/package=FRegSigCom}
}

@article{WangRenninger2025,
    author  = {Wang, Jiaxin and Renninger, Heidi J.},
    title   = {{SapFlower}: An automated tool for sap flow data preprocessing, gap-filling, and analysis using deep learning},
    journal = {New Phytologist},
    year    = {2025},
    volume  = {246},
    number  = {5},
    pages   = {2324--2345},
    doi     = {10.1111/nph.70107}
}

@article{Zhu2022,
    author  = {Zhu, Songyan and Clement, Robert and McCalmont, Jon and Davies, Christian A. and Hill, Timothy},
    title   = {Stable gap-filling for longer eddy covariance data gaps: A globally validated machine-learning approach for carbon dioxide, water, and energy fluxes},
    journal = {Agricultural and Forest Meteorology},
    year    = {2022},
    volume  = {314},
    pages   = {108777},
    doi     = {10.1016/j.agrformet.2021.108777}
}

@article{Hastie2020,
    author  = {Hastie, Trevor},
    title   = {Ridge Regularization: An Essential Concept in Data Science},
    journal = {Technometrics},
    year    = {2020},
    volume  = {62},
    number  = {4},
    pages   = {426--433},
    doi     = {10.1080/00401706.2020.1791959}
}

@article{UssetStaicuMaity2016,
  author  = {Usset, Joseph and Staicu, Ana-Maria and Maity, Arnab},
  title   = {Interaction models for functional regression},
  journal = {Computational Statistics \& Data Analysis},
  year    = {2016},
  volume  = {94},
  pages   = {317--329},
  doi     = {10.1016/j.csda.2015.08.020}
}

@article{FengZhangTong2022,
  author  = {Feng, Sanying and Zhang, Menghan and Tong, Tiejun},
  title   = {Variable selection for functional linear models with strong heredity constraint},
  journal = {Annals of the Institute of Statistical Mathematics},
  year    = {2022},
  volume  = {74},
  number  = {2},
  pages   = {321--339},
  doi     = {10.1007/s10463-021-00798-z}
}

\end{document}